\documentclass[a4paper,UKenglish,cleveref,autoref,thm-restate]{lipics-v2021}

\hideLIPIcs  

\title{Cover semantics beyond distributivity} 

\author{Jim {de Groot}}{Mathematical Institute, University of Bern, Bern, Switzerland}{jim.degroot@unibe.ch}{https://orcid.org/0000-0003-1375-6758}{}

\author{Nachiappan Valliappan}{School of Informatics, University of Edinburgh, Edinburgh, Scotland}{nachivpn@gmail.com}{https://orcid.org/0000-0002-9358-3852}{}

\authorrunning{J. de Groot and N. Valliappan} 

\Copyright{Jim de Groot and Nachiappan Valliappan} 



\category{} 

\relatedversion{} 

\funding{Jim de Groot was supported by Swiss National Science
  Foundation (SNSF) grant number~200021\_215157 and Nachiappan
  Valliappan was supported by a Royal Society Newton International
  Fellowship project titled ``Compositional Normalisation with Modal
  Types''.}

\acknowledgements{We thank Ian Shillito, Robert Atkey and Tarmo
  Uustalu for insightful discussions on cover semantics, and the
  anonymous reviewers for their suggestions and feedback on this
  article.}

\nolinenumbers 

\EventEditors{Corina C\^{\i}rstea and Yannick Forster}
\EventNoEds{2}
\EventLongTitle{35th EACSL Annual Conference on Computer Science Logic (CSL 2027)}
\EventShortTitle{CSL 2027}
\EventAcronym{CSL}
\EventYear{2027}
\EventDate{January 26--29, 2027}
\EventLocation{Brighton, UK}
\EventLogo{}
\SeriesVolume{403}
\ArticleNo{31}

\theoremstyle{definition}
\newtheorem{definition2}[theorem]{Definition}

\usepackage[dvipsnames]{xcolor}
\usepackage{proof}
\usepackage{stmaryrd}
\usepackage{wasysym}
\usepackage{mathpartir} 
\usepackage{tikz}
\usepackage{booktabs} 

\newcommand{\mycase}[1]{\par\smallskip\noindent\textcolor{lipicsGray}{\textbf{Case #1.}}}

\newcommand{\power}{\mathcal{P}}         
\newcommand{\family}[1]{\mathrm{Set}^{#1}}           
\newcommand{\pcov}{\vartriangleleft}        
\newcommand{\mcov}{\blacktriangleleft}   
\newcommand{\dcov}{\mathord{{\vartriangleleft\kern-7pt{\cdot}\kern2pt}}}
\newcommand{\bcov}{\mathord{{\vartriangleleft\kern-10.55pt{-}\kern0pt}}}
\newcommand{\Prop}{\mathrm{Prop}}        

\DeclareMathOperator{\Loc}{Loc}

\newcommand{\Mon}{\mathord{\ocircle}}

\renewcommand{\iff}{\quad\text{iff}\quad}
\renewcommand{\phi}{\varphi}
\newcommand{\I}{\mathcal{I}}
\newcommand{\ts}[1]{\llbracket #1 \rrbracket}
\DeclareMathOperator{\Ant}{\mathsf{Ant}}
\DeclareMathOperator{\Ne}{\mathsf{Ne}}
\DeclareMathOperator{\Nf}{\mathsf{Nf}}
\DeclareMathOperator{\Tm}{\mathsf{Tm}}
\newcommand{\Ctx}{\mathsf{Ctx}}
\DeclareMathOperator{\vdashv}{\vdash_{\textup{\tiny{VAR}}}}
\DeclareMathOperator{\vdashne}{\vdash_{\textup{\tiny{NE}}}}
\DeclareMathOperator{\vdashnf}{\vdash_{\textup{\tiny{NF}}}}

\newcommand{\MSf}{\mathcal{MS}4}

\newcommand{\op}[1]{\langle #1 \rangle}

\newcommand{\lp}{LPC}

\newcommand{\Pos}{\mathbf{L}}            
\newcommand{\LL}{\mathcal{L}}            
\newcommand{\LLN}{\mathcal{N}}           
\newcommand{\LLctx}{\mathsf{Ctx}_{\Pos}}
\newcommand{\LLcov}{\vartriangleleft_{\LL}}
\newcommand{\LLv}{V_{\LL}}
\newcommand{\LLmo}{\mo{M}_{\LL}}          
\newcommand{\LLNcov}{\vartriangleleft_{\LLN}}
\newcommand{\LLNv}{V_{\LLN}}
\newcommand{\LLNmo}{\mo{M}_{\LLN}}        

\newcommand{\WL}{\mathcal{WL}}
\newcommand{\WLvdash}{\vdash_{\WL}}
\newcommand{\WLmodels}{\models_{\WL}}
\newcommand{\WLcov}{\pcov_{\WL}}
\newcommand{\WLv}{V_{\WL}}
\newcommand{\WLmo}{\mo{M}_{\WL}}

\newcommand{\Modal}{\mathbf{M}}
\newcommand{\ML}{\mathcal{M}}
\newcommand{\MLctx}{\mathsf{Ctx}_{\Modal}}
\newcommand{\MLcov}{\vartriangleleft_{\ML}}
\newcommand{\MLmcov}{\blacktriangleleft_{\ML}}
\newcommand{\MLv}{V_{\ML}}
\newcommand{\MLmo}{\mo{M}_{\ML}}

\newcommand{\FO}{\mathbf{F}}
\newcommand{\FOL}{\mathcal{F}}
\newcommand{\FOctx}{\mathsf{Ctx}_{\FO}}
\newcommand{\FOcov}{\vartriangleleft_{\FOL}}
\newcommand{\FOdom}{U_{\FOL}}
\newcommand{\FOmo}{\mathfrak{M}_{\FOL}}
\newcommand{\FOi}{\I_{\FOL}}

\renewcommand{\st}{\mathrm{st}}
\newcommand{\Var}{\mathrm{Var}}
\newcommand{\Cons}{\mathrm{Cons}}
\newcommand{\Pred}{\mathrm{Pred}}
\newcommand{\Terms}{\mathrm{Terms}}

\newcommand{\mo}{\mathfrak}
\newcommand{\mc}{\mathcal}

\newcommand{\Rcovr}{(\textsc{$\pcov$-id})}
\newcommand{\Rcovb}{(\textsc{${\pcov}{\bot}$})}
\newcommand{\Rcovj}{(\textsc{${\pcov}{\vee}$})}
\newcommand{\Rcovw}{(\textsc{${\pcov}_{\WL}{\vee}$})}
\newcommand{\RcovE}{(\textsc{${\pcov}{\exists}$})}
\newcommand{\Mcovm}{(\textsc{${\mcov}{\heartsuit}$})}
\newcommand{\Mcovb}{(\textsc{${\mcov}{\bot}$})}
\newcommand{\Mcovj}{(\textsc{${\mcov}{\vee}$})}

\newcommand{\topr}{(\textsc{$\top$-in})}
\newcommand{\botr}{(\textsc{$\bot$-el})}
\newcommand{\hypr}{(\textsc{hyp})}

\newcommand{\andi}{(\textsc{$\wedge$-in})}
\newcommand{\andel}{(\textsc{$\wedge$-el$_1$})}
\newcommand{\ander}{(\textsc{$\wedge$-el$_2$})}
\newcommand{\oril}{(\textsc{$\vee$-in$_1$})}
\newcommand{\orir}{(\textsc{$\vee$-in$_2$})}
\newcommand{\ore}{(\textsc{$\vee$-el})}
\newcommand{\orew}{(\textsc{$\vee$-mon})}
\newcommand{\orid}{(\textsc{$\vee$-id})}
\newcommand{\oriw}{(\textsc{$\vee$-wk})}
\newcommand{\orcomm}{(\textsc{$\vee$-comm})}

\newcommand{\monr}{(\textsc{$\heartsuit$-mon})}
\newcommand{\alli}{(\textsc{$\forall$-in})}
\newcommand{\alle}{(\textsc{$\forall$-el})}
\newcommand{\exi}{(\textsc{$\exists$-in})}
\newcommand{\exe}{(\textsc{$\exists$-el})}
\newcommand{\emb}{(\textsc{Prop-emb})}
\renewcommand{\mp}{(\textup{\textsc{mp}})}

\newcommand{\pc}{\ensuremath{\mathrm{\lp}}}
\newcommand{\pcmo}{\mo{M}_{\pc}}        

\newcommand{\Base}{\mathrm{Base}}
\DeclareMathOperator{\unit}{\mathsf{unit}}
\DeclareMathOperator{\abort}{\mathsf{abort}}
\DeclareMathOperator{\pairKw}{\mathsf{pair}}
\newcommand{\pair}[2]{\pairKw\,#1\,#2}
\DeclareMathOperator{\fst}{\mathsf{fst}}
\DeclareMathOperator{\snd}{\mathsf{snd}}
\DeclareMathOperator{\inl}{\mathsf{inl}}
\DeclareMathOperator{\inr}{\mathsf{inr}}
\DeclareMathOperator{\matchKw}{\mathsf{match}}
\newcommand{\match}[5]{\matchKw\,#1\,(#2 \mapsto #3)\,(#4 \mapsto #5)}

\DeclareMathOperator{\teq}{\approx}
\newcommand{\etaU}{\eta_1}
\newcommand{\etaE}{\eta_0}
\newcommand{\etaP}{\eta_\times}
\newcommand{\etaS}{\eta_+}
\newcommand{\betaPF}{\beta_{\times1}}
\newcommand{\betaPS}{\beta_{\times2}}
\newcommand{\betaSL}{\beta_{+1}}
\newcommand{\betaSR}{\beta_{+2}}
\newcommand{\piEE}{\pi^{E}_{0}}
\newcommand{\piES}{\pi^{E}_{+}}
\newcommand{\piIE}{\pi^{I}_{0}}
\newcommand{\piIS}{\pi^{I}_{+}}
\newcommand{\etaSS}{\eta^{\dagger}_+}
\newcommand{\etaES}{\eta^{\dagger}_0}

\DeclareMathOperator{\id}{\mathsf{id}}
\DeclareMathOperator{\comp}{\circ}
\DeclareMathOperator{\after}{\comp}
\DeclareMathOperator{\projl}{\mathsf{proj}_1}
\DeclareMathOperator{\projr}{\mathsf{proj}_2}
\newcommand{\pairm}[2]{\langle#1,#2\rangle}
\DeclareMathOperator{\inlm}{\mathsf{inj}_1}
\DeclareMathOperator{\inrm}{\mathsf{inj}_2}
\newcommand{\matchm}[2]{[#1,#2]}
\DeclareMathOperator{\term}{\mathsf{term}}
\DeclareMathOperator{\init}{\mathsf{init}}
\DeclareMathOperator{\point}{\eta}
\DeclareMathOperator{\join}{\mu}
\DeclareMathOperator{\algM}{\ell} 
\newcommand{\algO}[1]{\mathbb{#1}} 
\newcommand{\eval}[1]{\llbracket #1 \rrbracket} 
\newcommand{\algC}[2]{\mc{A}(#1,#2)}

\DeclareMathOperator{\CovF}{\mathcal{K}}
\DeclareMathOperator{\NCovF}{\mathcal{K}}
\newcommand{\Cov}[1]{\CovF{#1}}
\newcommand{\NCov}[2]{\NCovF{#2}_{#1}}
\DeclareMathOperator{\iden}{\mathsf{iden}}
\newcommand{\trans}[1]{\mathsf{trans}\langle#1\rangle}
\NewDocumentCommand{\natto}{}{\xrightarrow{{\cdot}}{}}
\newcommand{\map}[1]{\trans{\iden \after #1}}

\DeclareMathOperator{\leaf}{\mathsf{return}}
\DeclareMathOperator{\dead}{\mathsf{abort}}
\DeclareMathOperator{\branch}{\mathsf{match}}

\begin{document}

\maketitle

\begin{abstract}
  Cover semantics is an approach to modelling non-classical logics,
  pioneered by Goldblatt, that can be understood as a generalisation
  of Beth-Kripke-Joyal semantics for intuitionistic propositional
  logic. The versatility of cover semantics has been demonstrated in
  recent results that show how cover semantics can be used to
  constructively prove meta-logical results such as completeness,
  consistency and normalisation for a variety of logics with an
  intuitionistic base. In this work, we take a step backwards and show
  that this versatility runs deeper than previously shown. We show
  that cover semantics can as well be used for logics that forego the
  intuitionistically characteristic distribution of conjunction over
  disjunction. We begin with cover semantics for a non-distributive
  positive logic, i.e.~without implication or negation, known as
  lattice logic and show how it can be extended to model complex
  systems with a lattice base including a positive modal logic,
  first-order lattice logic, and a typed program calculus with
  commuting conversions that corresponds to lattice logic.
\end{abstract}

\section{Introduction}


 Cover systems provide an alternative approach for modelling the truth
 of logical formulas, compared to the widely used truth-functional
 approach of classical propositional logic and the relational approach
 of Kripke's semantics for intuitionistic and modal
 logics~\cite{Kripke59,Kripke65}.
 The origins of cover semantics can be traced to the topological
 notion of \emph{local truth}, where a logical formula is locally true
 at a world $w$ when $w$ has a \emph{cover}, e.g.~an open
 neighbourhood, in which the formula is true.
  This leads to a ``non-local'' interpretation for disjunctions:
  \begin{equation*}
    w \models \phi \vee \psi
      \iff \text{there exists a cover of } w
           \text{ in which every element satisfies } \phi \text{ or } \psi.
  \end{equation*}
  The key idea underlying cover semantics is to let go of the rigid
  structural assumption that covers must be open neighbourhoods in
  some topological space, and instead define them, for a given set~$W$
  of worlds, simply as a collection of subsets of $W$ for each
  world~$w \in W$.
  
  The use of cover systems dates back to Joyal~\cite{Kock76}, and the
  so-called \emph{Kripke-Joyal semantics} for intuitionistic logic in
  topoi~\cite{MacLaneMoerdijk92}.
  It was later popularised by Goldblatt, who initially used it to
  model a first-order logic characterised by
  quantales~\cite{Goldblatt06} using an interpretation for
  disjunctions reminiscent of Beth's semantics~\cite{Beth56}.
  Cover semantics has since been shown to be a remarkably versatile
  approach for modelling a variety of non-classical logics including
  intuitionistic modal
  logics~\cite{Goldblatt11a,Rogozin21,Valliappan26b}, relevance
  logic~\cite{Goldblatt11b}, and substructural
  logics~\cite{Goldblatt21,Goldblatt11c}.


  A central theme in Goldblatt's work on cover semantics is to give
  representations for the algebraic models of non-classical
  logics.
  %
  The starting point is a cover system $(W, \leq, \pcov)$,
  where $W$ is a set of worlds, $\leq$ a preorder on $W$, and ${\pcov}
  \subseteq W \times \power{(W)}$ a cover relation on $W$.
  A subset~$A \subseteq W$ is called an \emph{upset} when $w \in A$
  and $w \leq v$ imply $v \in A$, and \emph{localised} when $w \pcov
  \alpha \subseteq A$ implies $w \in A$.
  Under suitable conditions, Goldblatt shows that the
  collection of localised upsets of a cover system represent algebras 
  such as locales and Heyting algebras.
  %
%

  Despite its mathematical elegance, Goldblatt's top-down representation-led
  approach to cover semantics is not always amenable to standard techniques
  used to constructively analyse a logic and its proof system.
  For example, Goldblatt's cover semantics for quantified lax logic does
  not support the construction of a Henkin-style model without prime
  filters~\cite[Section 8]{Goldblatt11a} even though it is shown sound
  and complete via a representation theorem.
%
%
  This is unfortunate, because cover semantics is exceptionally well
  suited for constructive proofs.
  Recent work by Valliappan~\cite{Valliappan26b} provides cover
  semantics amenable to constructive completeness proofs for
  propositional intuitionistic logic as well as several modal
  extensions, but their work is limited to distributive logics.
  Remedying this limitation is the starting point of our work.
  

  In this paper we revisit cover semantics for (not necessarily distributive)
  lattices, which models the logic known as lattice
  logic~\cite{ResPao05}, non-distributive positive
  logic~\cite{DalChi76,ConEA21}, finite~sum-product
  logic~\cite{CocSee01} and weak positive logic~\cite{BezEA24}.
  This logic originates from Dalla Chiara~\cite{DalChi76},~%
  in the context of quantum logics.
  %
  Subsequently, non-distributive logics have been studied extensively,
  from the perspective of proof
  theory~\cite{DalChi76,ResPao05,CocSee01},
  semantics
  \cite{Urq78,ResPao05,Geh06,ConEA21,Gro24-vb-ll},
  and duality theory~\cite{Urq78,Har92,HarDun97,BezEA24,BezCarMor26}.
%
  Besides quantum logic, non-distributivity is also a common
  phenomenon in theoretical computer science~\cite{Gir87,Moo97} and
  linguistics~\cite{Lam58,Vri17}.

  Our work on lattice logic improves upon Goldblatt's representation
  of lattices~\cite{Goldblatt17} in two prominent ways.
  First, we minimise the definition of a cover system for lattice
  logic by stripping the preorder.
  This liberates the construction of models from routine overhead, and
  allows us to unveil an embedding of lattice logic into a suitable
  classical monotone modal logic, which is simpler than existing
  translations that use two-sorted semantics~\cite{Har20,DomEA22}.
  Second, we leverage the convenience of our reformulation for
  constructively proving completeness and normalisation.
  After setting up this propositional basis, we extend our development
  in three different directions to illustrate the power of cover
  semantics to surpass existing results.
  We prove completeness constructively for three important extensions,
  namely with modal operators, quantifiers and predicates, and proof
  terms accompanied by an equational theory.
  
  \smallskip\noindent
  \textbf{1. Modal lattice logic.}  
  In \cref{sec:mll}, we show that cover semantics for lattice logic
  can be extended to accommodate modal operators.
  We begin by adding a monotone modal operator~$\heartsuit$ to lattice
  logic and interpret the resulting logic using a second cover
  relation~$\mcov$.
  A unique outcome of this study is a constructive proof of
  completeness for a positive modal logic.
  We then show how additional modal axioms can be handled in the
  semantics.
  
  \smallskip \noindent
  \textbf{2. First-order lattice logic.}  In
  Section~\ref{sec:fo}, we enrich lattice logic with constants,
  predicates and quantifiers.
  %
  By adapting Goldblatt's original proof of completeness for
  first-order intuitionistic logic~\cite{Goldblatt11a} to the setting
  of lattice logic, we show that cover systems
  constructively model first-order logics without the distributivity
  of conjunction over disjunction.
  
  \smallskip \noindent
  \textbf{3. Program calculus.}  Finally, in \cref{sec:pc}, we define
  and analyse a typed program calculus~\pc{} based on lattice logic,
  and present a proof-relevant refinement of cover semantics that
  models its equational theory.
  We identify a categorical semantics for \pc{} that validates
  \emph{commuting conversions} and show that the refined cover
  semantics of \pc{} is an instance of it.
  Cover models notably allow us to conduct an independent and isolated
  analysis of commuting conversions for sum types in the absence of
  functions (which force distributivity), untangling a notoriously
  difficult combination in the study of typed lambda
  calculi~\cite{AltenkirchDHS01,FioreS99,Lindley07}.
  %


\section{Lattice logic}\label{sec:ll}

  Lattice logic is a ``positive'' sublogic of intuitionistic logic,
  i.e.~a logic that omits implication and negation.
  Formally, we define the language $\Pos$ and contexts $\LLctx$ by:
  \begin{align*}
   \phi ::= p\in\Prop
     \mid \top
     \mid \bot
     \mid \phi \land \phi
     \mid \phi \lor \phi
     & &
  \Gamma ::= \cdot \mid \Gamma , \phi
  \end{align*}
  Here $\Prop$ denotes a set of atomic proposition letters.  As usual,
  $\top$ denotes truth, $\bot$ denotes falsity, $\land$ denotes
  conjunction and $\lor$ denotes disjunction.
  The connectives~$\land$ and $\lor$ have equal operator precedence
  and associate to the right.
  Note that a context~$\Gamma$ is simply a finite list of formulas,
  with $\cdot$ denoting the empty list.
  

\begin{definition2}\label{def:ll-system}
  A sequent-style natural deduction proof system for lattice logic $\LL$ can
  be given using the following inference rules.
  A \emph{judgement}~$\Gamma \vdash \phi$ asserts that formula~$\phi$
  has a proof under the assumption that all formulas in
  context~$\Gamma$ have a proof.
  \begin{align*}
    &\infer[\hypr]{\Gamma \vdash \phi}{\phi \in \Gamma}
    &&\infer[\topr]{\Gamma \vdash \top}{}
    &&\infer[\botr]{\Gamma \vdash \phi}{\Gamma \vdash \bot} \\[.05in]
    &\infer[\andel]{\Gamma \vdash \phi}{\Gamma \vdash \phi \wedge \psi}
    &&\infer[\ander]{\Gamma \vdash \psi}{\Gamma \vdash \phi \wedge \psi}
    &&\infer[\andi]{\Gamma \vdash \phi \wedge \psi}{\Gamma \vdash \phi \quad \Gamma \vdash \psi} \\[.05in]
    &\infer[\oril]{\Gamma \vdash \phi \vee \psi}{\Gamma \vdash \phi}
    &&\infer[\orir]{\Gamma \vdash \phi \vee \psi}{\Gamma \vdash \psi}
    &&\infer[\ore]{\Gamma \vdash \chi}{\Gamma \vdash \phi \vee \psi \quad \phi \vdash \chi \quad \psi \vdash \chi}
  \end{align*}
  For $\Delta \in \LLctx$, we write $\Gamma \vdash \Delta$ to denote that
  $\Gamma \vdash \phi_i$ for all $\phi_i \in \Delta$.
\end{definition2}
 
The inference rules consist of introduction ($\textsc{-in}$)
and elimination  ($\textsc{-el}$) rules.
Observe how the $\ore$ rule departs from the usual one in
intuitionistic logic: the context variable~$\Gamma$ is absent in two
of its premises.
This prevents the proof system from admitting
distributivity of conjunction over disjunction, i.e.~%
$\phi \wedge (\psi \vee \chi) \not \vdash (\phi \wedge \psi) \vee
(\phi \wedge \chi)$.
%


\begin{lemma}[Cut admissibility]\label{lem:lc-cut}
  If $\Gamma \vdash \Delta$ and
  $\Delta \vdash \phi$ then $\Gamma \vdash \phi$.
\end{lemma}
\begin{proof}
  By induction on the derivation of the judgement~$\Delta \vdash \phi$.
\end{proof}

\subsection{Cover models for lattice logic}

  The cover systems used in this paper arise from those
  in~\cite[Section~2]{Goldblatt17} by leaving out the preorder
  and the refinement condition.

\begin{definition2}\label{def:cover-system}
  A \emph{cover system} for lattice logic is a tuple~$(W, \pcov)$
  consisting of a set~$W$ of ``worlds'' and a \emph{cover relation}
  ${\pcov} \subseteq W \times \power(W)$ that satisfies the following
  conditions:
  \begin{align}\tag{identity}\label{cov:id}
    &w \pcov \{w\} \\
  \tag{transitivity}\label{cov:tr}
    \text{if } w \pcov \alpha
    \text{ and } v \pcov \alpha_v
    \text{ for all } v \in \alpha,
    \text{ then } &w \pcov \bigcup_{v \in \alpha} \alpha_v
  \end{align}
  For a set $\alpha \subseteq W$ and world~$w \in W$, we say $\alpha$
  \emph{covers} $w$, or $w$ is \emph{covered by} $\alpha$, when $w \pcov \alpha$.
  We say that a set $A$ is \emph{localised} if it contains all worlds
  that are covered by some subset of $A$, and write $\Loc(W, \pcov)$
  for the collection of localised subsets of $(W, \pcov)$.
\end{definition2}

  A cover $\alpha$ of a world $w$ may be understood as a
  ``locality'' of knowledge states capturing knowledge local to $w$.
  A localised subset can then be thought of as a set closed under local knowledge.
  Closing a subset under locality yields the \emph{locality operator}
  $\op{\pcov}$ on $\power(W)$, given by
  $\op{\pcov}A := \{ w \in W \mid w \pcov \alpha \subseteq A \text{ for some } \alpha \}$.
  A set $A \subseteq W$ is localised if
  $\op{\pcov}A \subseteq A$.
  Moreover, $\op{\pcov}$ is \emph{monotonic} (i.e.~$A \subseteq B$ implies
  $\op{\pcov}A \subseteq \op{\pcov}B$),
  and~\eqref{cov:id} and~\eqref{cov:tr} entail that it is
  \emph{inflationary} (i.e.~$A \subseteq \op{\pcov}A$)
  and \emph{idempotent} (i.e.~$\op{\pcov}{\op{\pcov}{A}} = \op{\pcov}{A}$).
  We have:

  
\begin{lemma}\label{lem:localised}
  Let $(W, \pcov)$ be a cover system. 
  \begin{enumerate}
    \item \label{it:loc-0}
          The operator~$\op{\pcov}$ is monotonic, inflationary and idempotent,
          hence a closure operator.
    \item \label{it:loc-1}
          For any $A \subseteq W$, the set $\op{\pcov}{A}$ is localised. 
    \item \label{it:loc-2}
          The intersection of an arbitrary collection of localised subsets
          of $(W, \pcov)$ is localised.
  \end{enumerate}
\end{lemma}

\begin{definition2}\label{def:cover-model}
  A \emph{cover model} for lattice logic is a triple $\mo{M} = (W,
  \pcov, V)$ consisting of a cover system~$(W, \pcov)$ and a
  valuation~$V : \Prop \to \Loc(W, \pcov)$ of propositional atoms as
  localised subsets of $(W, \pcov)$.  The truth of formulas at a world
  $w$ is defined recursively as follows:
  \begin{alignat*}{2}
    &\mo{M}, w \models p
    &&\iff w \in V(p) \\
    &\mo{M}, w \models \top
    &&\phantom{\iff}\text{always} \\
    &\mo{M}, w \models \bot
    &&\iff w \pcov \emptyset \\
    &\mo{M}, w \models \phi \wedge \psi
    &&\iff \mo{M}, w \models \phi \text{ and } \mo{M}, w \models \psi \\
    &\mo{M}, w \models \phi \vee \psi
    &&\iff \text{there exists } \alpha
           \text{ s.t. } w \pcov \alpha
           \text{ and for all $v \in \alpha$, } 
           \mo{M}, v \models \phi \text{ or } \mo{M}, v \models \psi
  \end{alignat*}
  We denote by $\ts{\phi}^{\mo{M}} := \{ w \in W \mid \mo{M}, w \models \phi \}$
  the \emph{truth set} of $\phi$.
  We extend this to contexts via
  $\ts{\Gamma}^{\mo{M}} = \bigcap_{\psi \in \Gamma} \ts{\psi}^{\mo{M}}$,
  and drop the superscript $\mo{M}$ when it is clear from context. 
  We write $\Gamma \models^{\mo{M}} \phi$ when $\ts{\Gamma}^{\mo{M}}
  \subseteq \ts{\phi}^{\mo{M}}$, and $\Gamma \models_{\LL} \phi$ when
  $\Gamma \models^{\mo{M}} \phi$ for all cover models~$\mo{M}$.
\end{definition2}

\vspace{.1em}
\noindent
\begin{minipage}{.75\textwidth}
\begin{example}
  Consider the cover model $(W, \pcov, V)$ with
  $W = \{ w, v , u \}$ and with $\pcov$ given by
  $w \pcov \{ v , u \}$ and $x \pcov \{ x \}$ for all $x \in W$.
  Define $V(p) = \{ w \}$, $V(q) = \{ v \}$ and $V(r) = \{ u \}$.
  Then $w \models p \wedge (q \vee r)$ but $w \not\models (p \wedge q)
  \vee (p \wedge r)$,
  so the model invalidates distributivity.
\end{example}
\end{minipage}
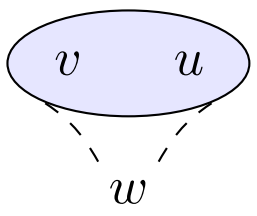
\begin{minipage}{.25\textwidth}
  \begin{center}
  \begin{tikzpicture}
      \draw[fill=blue!10] (0,.85) ellipse (.8cm and .35cm);
      \node (w) at (0,0) {$w$};
      \node (v) at (-.4,.85) {$v$};
      \node (u) at ( .4,.85) {$u$};
      \draw[dashed, bend right=15] (-.2,.2) to (-.62,.63);
      \draw[dashed, bend left=15]  ( .2,.2) to ( .62,.63);
  \end{tikzpicture}
  \end{center}
\end{minipage}

\vspace{1em}


  A straightforward induction on the structure of $\phi$ proves
  the following analogue of the persistence or heredity property
  from intuitionistic logic.

\begin{lemma}\label{lem:persistence}
  For any cover model~$\mo{M}$ and formula $\phi \in \Pos$
  the set $\ts{\phi}^{\mo{M}}$ is localised.
\end{lemma}


\begin{proposition}[Soundness]\label{prop:ll-sound}
  For all $\Gamma \in \LLctx$ and $\phi \in \Pos$,
  $\Gamma \vdash \phi$ implies $\Gamma \models_{\LL} \phi$.
\end{proposition}
\begin{proof}
  By induction on the derivation of the judgement~$\Gamma \vdash
  A$, we show $\ts{\Gamma}^{\mo{M}} \subseteq \ts{\phi}^{\mo{M}}$ for
  an arbitrary model~$\mo{M}$.
  The interesting cases are that of~\botr{} and~\ore{}.
  For \botr, the induction hypothesis gives us $\ts{\Gamma} \subseteq
  \ts{\bot}$.
  Since $\ts{\bot} = \op{\pcov}{\emptyset} \subseteq
  \op{\pcov}{\ts{\phi}}$ by \cref{lem:localised}\eqref{it:loc-0}, we
  can conclude $\ts{\Gamma} \subseteq \ts{\phi}$ as desired, by invoking
  \cref{lem:persistence} for the formula~$\phi$ which gives
  us~$\op{\pcov}{\ts{\phi}} \subseteq \ts{\phi}$.
  A similar argument applies for \ore{} by applying
  \cref{lem:persistence} on the concluding formula~$\chi$.
\end{proof}

\subsection{Completeness}\label{subsec:ll-completeness}

  We prove completeness of $\LL$ with respect to cover semantics
  by constructing a canonical model~$\LLmo$ 
  in which entailment ($\Gamma \models^{\LLmo} \phi$)
  coincides with derivability ($\Gamma \vdash \phi$).

\begin{definition2}\label{def:canon-mod}
  For $\phi \in \Pos$, we denote by
  $\Ant(\phi) := \{ \Gamma \in \Ctx \mid \Gamma \vdash \phi \}$
  the set of \emph{antecedents} of a formula~$\phi$.
  Define the relation ${\LLcov}\subseteq \Ctx \times
  \mathcal{P}(\Ctx)$ inductively by:
  \begin{equation*}
    \infer[\Rcovr]{\Gamma \LLcov \{ \Gamma \}}{\ } \quad  
    \infer[\Rcovb]{\Gamma \LLcov \emptyset}{\Gamma \in \Ant(\bot)} \quad
    \infer[\Rcovj]{\Gamma \LLcov \alpha_1 \cup \alpha_2}{\Gamma \in \Ant(\phi \vee \psi) \quad \{ \phi \} \LLcov \alpha_1 \quad \{ \psi \} \LLcov \alpha_2}
  \end{equation*}
   Observe that this relation is ``proof-relevant'' in the sense that
   a relationship~$\Gamma \LLcov \alpha$ is witnessed by a derivation
   tree constructed using the above inference rules.
\end{definition2}

\begin{lemma}\label{lem:cover}
  $(\LLctx, \LLcov)$ is a cover system,
  and $\Ant(\phi) \in \Loc(\LLctx, \LLcov)$ for all $\phi \in \Pos$.
\end{lemma}

  Define the canonical valuation $\LLv$ for $(\LLctx, \LLcov)$
  by $\LLv(p) = \Ant(p)$. Then $\LLmo = (\LLctx, \LLcov, \LLv)$ is a
  cover model.
  We can now prove (constructively) that the set of antecedents of any $\phi \in \Pos$
  is identical to its truth set in $\LLmo$, i.e.~$\Ant(\phi) = \ts{\phi}^{\LLmo}$.
  In other words:
   
\begin{lemma}[Truth lemma]\label{lem:truth}
  For any $\phi \in \Pos$ and $\Gamma \in \LLctx$, we have
  $\Gamma \vdash \phi$ iff $\LLmo, \Gamma \models \phi$.
\end{lemma}
\begin{proof}
  We use induction on the structure of $\phi$.
  The cases for $\phi = \top$ and $\phi = p \in \Prop$ hold by definition,
  and that for $\phi = \psi \wedge \chi$ is routine.
  %
    If $\phi = \bot$ and $\Gamma \vdash \bot$ then $\Gamma \LLcov \emptyset \subseteq \ts{\bot}$,
    so $\LLmo, \Gamma \models \bot$.
    Conversely, if $\LLmo, \Gamma \models \bot$
    then $\Gamma \in \op{\LLcov}\emptyset$,
    hence by monotonicity of $\op{\LLcov}$ and localisation of $\Ant(\bot)$, we have
    $\Gamma \in \op{\LLcov}(\Ant(\bot)) \subseteq \Ant(\bot)$.
    This implies~$\Gamma \vdash \bot$.

    Lastly, if $\phi = \psi \vee \chi$ and $\Gamma \vdash \psi \vee
    \chi$ then $\Rcovr$ and induction entail $\{ \psi \} \LLcov \{ \{
    \psi \} \} \subseteq \ts{\psi}$, and $\{ \chi \} \LLcov \{ \{ \chi
    \}\} \subseteq \ts{\chi}$.  Therefore $\Rcovj$ gives $\Gamma
    \LLcov \{ \{ \psi \}, \{ \chi \} \} \subseteq \ts{\psi} \cup
    \ts{\chi}$, so by definition $\LLmo, \Gamma \models \psi \vee
    \chi$.
    For the converse, assume $\LLmo, \Gamma \models \psi \vee \chi$.
    Then by definition, induction, monotonicity of $\op{\LLcov}$
    and the fact that $\Ant(\psi \vee \chi)$ is localised, we find
    $
      \Gamma
        \in \op{\LLcov}(\ts{\psi} \cup \ts{\chi})
        = \op{\LLcov}(\Ant(\psi) \cup \Ant(\chi))
        \subseteq \op{\LLcov}(\Ant(\psi \vee \chi))
        \subseteq \Ant(\psi \vee \chi).
    $
    So~$\Gamma \vdash \psi \vee \chi$.
\end{proof}


\begin{theorem}\label{thm:ll-complete}
  For any $\Gamma \in \LLctx$ and $\phi \in \Pos$, we have
  $\Gamma \models_{\LL} \phi$ if and only if $\Gamma \vdash \phi$.
\end{theorem}
\begin{proof}
  The direction from right to left is soundness.
  For the converse, note that for each $\psi \in \Gamma$,
  combining $\hypr$ and~\cref{lem:truth} gives $\LLmo, \Gamma \models
  \psi$.  Therefore $\Gamma \in \bigcap_{\psi \in \Gamma} \ts{\psi}$,
  so that the assumption $\Gamma \models_{\LL} \phi$ entails $\Gamma
  \in \ts{\phi}$, i.e.~$\LLmo, \Gamma \models \phi$,
  hence $\Gamma \vdash \phi$ by \cref{lem:truth}.
\end{proof}

\subsection{Embedding lattice logic into classical monotone modal logic}\label{subsec:embedding}

  Let $\mathbf{C}$ be a classical modal language with one modal operator
  $\Mon$.
  Define the logic $\MSf$ as the extension of classical monotone modal logic
  with the axioms $p \to \Mon p$ and $\Mon\Mon p \to \Mon p$.
  Since cover systems correspond bijectively to neighbourhood frames
  satisfying counterparts of \eqref{cov:id} and \eqref{cov:tr},
  we can transfer the usual neighbourhood semantics for monotone modal
  logic~\cite{ArecesF09} 
  to models based on cover systems.
  Concretely, by a \emph{classical cover model} we mean a tuple $\mo{C} = (W, \pcov, V)$
  consisting of a cover system $(W, \pcov)$ and a valuation $V$ that assigns
  to each proposition letter $p$ a (not necessarily localised) subset $V(p)$
  of $W$.
  The classical connectives are interpreted as usual, and the modal operator
  is interpreted by
  \begin{equation*}
    w \models^{cl} \Mon \phi
      \iff w \pcov \alpha \subseteq \ts{\phi} \text{ for some cover } \alpha.
  \end{equation*}
  We write $\models^{cl}$ to highlight that we are interpreting classical
  modal formulas in a classical way. In particular, disjunction is interpreted
  extensionally, i.e.~$w \models^{cl} \phi \vee \psi$ if $w \models^{cl} \phi$ or
  $w \models^{cl} \psi$ (or both).
  Besides, note that if the cover relation is upward closed,
  i.e.~if $w \pcov \alpha \subseteq \beta$ implies $w \pcov \beta$,
  then we recover the interpretation from~\cite{Che80,Han03},
  given by $w \models^{cl} \Mon\phi$ iff $w \pcov \ts{\phi}$.

  We can use existing results for classical monotone modal logic
  from~\cite{Han03} to establish that the logic $\MSf$ is sound and complete
  with respect to the class of cover systems.

\begin{theorem}
  $\MSf$ is sound and complete with respect to
  the class of classical cover~models.
\end{theorem}
\begin{proof}
  Soundness follows from the fact that \eqref{cov:id} and \eqref{cov:tr} can be
  used to prove validity of the additional axioms (with respect to all valuations,
  not just the localised ones).
  For completeness, we use the fact that the axioms $p \to \Mon p$ and
  $\Mon\Mon p \to \Mon p$ are equivalent to
  dual KW-formulas~\cite[Definition~5.13]{Han03}.
  Therefore~\cite[Theorem~10.44]{Han03} entails that
  $\MSf$ is sound and complete with respect to the class of
  monotone neighbourhood models validating $p \to \Mon p$ and 
  $\Mon\Mon p \to \Mon p$.
  Since the monotone neighbourhood frames from~\cite{Han03} can be viewed as special cases
  of cover systems (namely those in which $w \pcov \alpha \subseteq \beta$
  implies $w \pcov \beta$), and on monotone neighbourhood frames
  \eqref{cov:id} and \eqref{cov:tr} precisely correspond to the two axioms,
  it follows that such monotone neighbourhood frames (viewed as cover systems)
  are contained in the class of all cover systems validating $\MSf$.
  This yields completeness.
\end{proof}

\begin{lemma}\label{lem:nu}
  Let $\mo{C} = (W, \pcov, V)$ be a classical cover model.
  Define $V^{\pcov}$ by $V^{\pcov}(p) = \op{\pcov}(V(p))$
  and let $\mo{C}^{\pcov} = (W, \pcov, V^{\pcov})$.
  Then $\mo{C}^{\pcov}$ is a cover model for lattice logic,
  and for all $\phi \in \Pos$ and $w \in W$ we have:
  $\mo{C}, w \models^{cl} t(\phi)$ if and only if $\mo{C}^{\pcov}, w \models \phi$.
\end{lemma}
\begin{proof}
  By \cref{lem:localised}\eqref{it:loc-1} $V^{\pcov}(p)$ is localised for
  each $p \in \Prop$, hence $\mo{C}^{\pcov}$ is a cover model for lattice logic.
  We prove the lemma by induction on $\phi$.
  The cases for $\phi = \top$ and $\phi = \psi \wedge \chi$ proceed as usual.
  If $\phi = p \in \Prop$ then we have $t(\phi) = \Mon p$ and
  \begin{equation*}
    \mo{C}, w \models^{cl} t(p)
      \iff \mo{C}, w \models^{cl} \Mon p
      \iff w \in \op{\pcov} V(p)
      \iff w \in V^{\pcov}(p)
      \iff \mo{C}^{\pcov}, w \models p.
  \end{equation*}
  The case for $\phi = \bot$ is similar.
  If $\phi = \psi \vee \chi$ then we have
  $t(\phi) = \Mon(t(\psi) \vee t(\chi))$ and we find
  \begin{align*}
    \mo{C}, w \models^{cl} t(\phi)
      &\iff \mo{C}, w \models^{cl} \Mon(t(\psi) \vee t(\chi)) \\
      &\iff w \in \op{\pcov} (\ts{t(\psi)}^{\mo{C}} \cup \ts{t(\chi)}^{\mo{C}}) \\
      &\iff w \in \op{\pcov} (\ts{\psi}^{\mo{C}^{\pcov}} \cup \ts{\chi}^{\mo{C}^{\pcov}})
      &\text{(induction hypothesis)} \\
      &\iff \mo{C}^{\pcov}, w \models \psi \vee \chi &&\qedhere
  \end{align*}
\end{proof}

\begin{theorem}
  For all $\phi \in \Pos$ and $\Gamma \in \LLctx$, we have
  $\Gamma \vdash \phi$ iff $t(\Gamma) \vdash_{\MSf} t(\phi)$.
\end{theorem}
\begin{proof}
  Suppose $\Gamma \vdash \phi$.
  Then $\Gamma \models \phi$ on the class of cover models for lattice logic.
  By \cref{lem:nu} we obtain $t(\Gamma) \models^{\MSf} t(\phi)$,
  so that completeness yields $t(\Gamma) \vdash_{\MSf} t(\phi)$.
  
  For the converse, suppose $t(\Gamma) \vdash_{\MSf} t(\phi)$.
  Then by soundness $t(\Gamma) \models^{\MSf} t(\phi)$ on the class of
  classical cover models.
  Let $\mo{M} = (W, \pcov, V)$ be an arbitrary cover model for lattice logic.
  Then it is also a classical cover model, and we have $V^{\pcov} = V$.
  Using \cref{lem:nu} again yields $\Gamma \models^{\mo{M}} \phi$.
  Completeness of lattice logic then entails $\Gamma \vdash \phi$.
\end{proof}

\subsection{Normalisation by Evaluation}\label{sec:ll-nbe}

In this subsection, we construct a different kind of canonical
model to show that every judgement derivable in lattice logic has a
derivation in normal form.
Our model construction closely follows the semantics-based
normalisation technique known as Normalisation by
Evaluation~(NbE)~\cite{BergerS91,BergerES98}.
The normal forms defined below serve the same purpose as a
``cut-free'' proof in sequent calculus and ensure that every
derivation satisfies the subformula property.
For example, observe how it prevents the rule $\andel$ from being
applied to $\andi$.

\begin{definition2}\label{def:lln-system}
  A judgement~$\Gamma \vdashnf \phi$ characterises derivations in
  normal form, while~$\Gamma \vdashne \phi$ characterises derivations
  in neutral form.
  The judgement~$\Gamma \vdashne \phi$ ensures that the formula~$\phi$
  is a subformula of some formula in $\Gamma$, while the
  judgement~$\Gamma \vdashnf \phi$ ensures that its derivation
  respects the subformula property, which means that at every
  inference step of its derivation the formulas in the premises are
  subformulas of some formula in the conclusion.
  
  \begin{align*}
    &\infer[\hypr]{\Gamma \vdashne \phi}{\phi \in \Gamma}
    &&\infer[\andel]{\Gamma \vdashne \phi}{\Gamma \vdashne \phi \wedge \psi}
    &&\infer[\ander]{\Gamma \vdashne \psi}{\Gamma \vdashne \phi \wedge \psi} 
    &&\infer[\emb]{\Gamma \vdashnf p}{\Gamma \vdashne p}\\[.05in]
    &\infer[\topr]{\Gamma \vdashnf \top}{}
    &&\infer[\botr]{\Gamma \vdashnf \phi}{\Gamma \vdashne \bot} 
    &&\infer[\andi]{\Gamma \vdashnf \phi \wedge \psi}{\Gamma \vdashnf \phi \quad \Gamma \vdashnf \psi}
    &&\infer[\oril]{\Gamma \vdashnf \phi \vee \psi}{\Gamma \vdashnf \phi} \\[.05in]
    &\infer[\orir]{\Gamma \vdashnf \phi \vee \psi}{\Gamma \vdashnf \psi} \hspace{-5em}
    &&&&\infer[\ore]{\Gamma \vdashnf \chi}{\Gamma \vdashne \phi \vee \psi \quad \phi \vdashnf \chi \quad \psi \vdashnf \chi} \hspace{-7em}
  \end{align*}
    For a formula~$\phi \in \Pos{}$, let us write~$\Ne(\phi) := \{
    \Gamma \in \Ctx \mid \Gamma \vdashne \phi \}$ for the set of
    neutral antecedents of $\phi$ and~$\Nf(\phi) := \{ \Gamma \in \Ctx
    \mid \Gamma \vdashnf \phi \}$ for the set of normal antecedents of
    $\phi$.
\end{definition2}

Recall that the essential character of the canonical model~$\LLmo$
used to prove completeness for lattice logic was its ability to equate
entailment in the model~$\LLmo$ with the derivability of the
corresponding judgement.
In contrast, we now desire a canonical model~$\LLNmo$ in which
entailment in $\LLNmo$ implies derivability
of the corresponding judgement in normal form, i.e.~$\Gamma
\models^{\LLNmo} \phi$ implies $\Gamma \vdashnf \phi$.
We will achieve this by proving a refinement of
the truth lemma characteristic of NbE algorithms known as
\emph{reification}, which states that~$\ts{\phi}^{\LLNmo} \subseteq
\Nf(\phi)$, and \emph{reflection}, which states that~$\Ne(\phi)
\subseteq \ts{\phi}^{\LLNmo}$.

Define a canonical relation ${\LLNcov}\subseteq \Ctx \times
\mathcal{P}(\Ctx)$ akin to the canonical relation~$\LLcov$ from
earlier by replacing all occurrences of $\Ant{}$ in the premises of
the rules with $\Ne{}$ as follows:
\begin{equation*}
  \infer[\Rcovr]{\Gamma \LLNcov \{ \Gamma \}}{\ } \quad  
  \infer[\Rcovb]{\Gamma \LLNcov \emptyset}{\Gamma \in \Ne(\bot)} \quad
  \infer[\Rcovj]{\Gamma \LLNcov \alpha_1 \cup \alpha_2}{\Gamma \in \Ne(\phi \vee \psi) \quad \{ \phi \} \LLNcov \alpha_1 \quad \{ \psi \} \LLNcov \alpha_2}
\end{equation*}
As before we can show that~$\LLNcov$ is a cover relation by repeating
the induction on its construction.
In light of this cover relation, we can further show that the
set~$\Nf(\phi)$ is a localised set of the cover
system~$(\Ctx,\LLNcov)$ for any formula~$\phi \in \Pos$.
This means we can define the canonical valuation by $\LLNv(p) =
\Nf(p)$, equating the truth of an atom with its normal antecedents.
Let us now define a canonical NbE model~$\LLNmo = (\LLctx, \LLNcov,
\LLNv)$.

\begin{lemma}[Reify-Reflect lemma]\label{lem:reify-reflect}
  For any $\phi \in \Pos$, $\ts{\phi}^{\LLNmo} \subseteq \Nf(\phi)$
  and $\Ne(\phi) \subseteq \ts{\phi}^{\LLNmo}$.
\end{lemma}
\begin{proof}
  By repeating the induction from \cref{lem:truth} on the structure of
  $\phi$.
\end{proof}

\begin{theorem}[Completeness of normal forms for lattice logic]\label{thm:ll-nbe}
  $\Gamma \vdash \phi$ if and only if $\Gamma \vdashnf \phi$.
\end{theorem}
\begin{proof}
  From left to right, note that for all $\psi \in \Gamma$ we have
  $\Gamma \in \Ne(\psi)$ by the $\hypr$ rule, which means $\Gamma
  \in \bigcap_{\psi \in \Gamma} \ts{\psi}^{\LLNmo} =
  \ts{\Gamma}^{\LLNmo}$, in light of \cref{lem:reify-reflect}.
  By soundness of lattice logic in \cref{prop:ll-sound} for the
  assumption~$\Gamma \vdash \phi$ we also have $\Gamma \in
  \ts{\phi}^{\LLNmo}$, which when combined with
  \cref{lem:reify-reflect} once again gives us~$\Gamma \in
  \Nf(\phi)$ and thus $\Gamma \vdashnf \phi$ as desired.
  The converse direction follows readily by induction on the
  derivation of the judgement~$\Gamma \vdashnf \phi$.
\end{proof}

\subsection{Digression: weak cover systems} 

  What happens if we drop \eqref{cov:id} from our cover systems?
  Let us call the resulting cover systems and models \emph{weak cover systems}
  and \emph{models}.
  We use the same definition of localised subsets and the interpretation from
  \cref{def:cover-model}, and prove persistence as in \cref{lem:persistence}.
  Then it turns out that this seemingly minor semantic modification has
  a large impact on~the~logic. 

\vspace{1em}
\noindent
\begin{minipage}{.75\textwidth}
\begin{example}
  Consider the cover system $(W, \pcov)$ with $W = \{ w, v \}$
  and $w \pcov \{ v \}$ and $v \pcov \{ v \}$.
  Then the localised subsets are $\emptyset, \{ w \}$ and~$W$.
  The set $\{ v \}$ is not localised, because $w \pcov \{ v \} \subseteq \{ v \}$
  and $w \notin \{ v \}$.
  Evaluate proposition letters $p$ and $q$ as $V(p) = \{ w \}$
  and $V(q) = \emptyset$. Then we have $w \models p$ while $w \not\models p \vee q$,
  invalidating $\oril$.
\end{example}
\end{minipage}
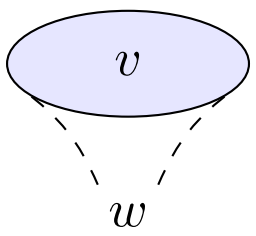
\begin{minipage}{.24\textwidth}
  \begin{center}
  \begin{tikzpicture}
      \draw[fill=blue!10] (0,1) ellipse (.8cm and .35cm);
      \node (w) at (0,0) {$w$};
      \node (v) at (0,1) {$v$};
      \draw[dashed, bend right=15] (-.2,.2) to (-.7,.83);
      \draw[dashed, bend left=15]  ( .2,.2) to ( .7,.83);
  \end{tikzpicture}
  \end{center}
\end{minipage}

\vspace{.8em}

\noindent
\begin{minipage}{.25\textwidth}
  
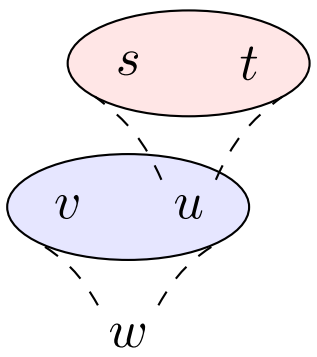
\begin{center}
  \begin{tikzpicture}
      \draw[fill=blue!10] (0,.85) ellipse (.8cm and .35cm);
      \draw[fill=red!10] (.4,1.8) ellipse (.8cm and .35cm);
      \node (w) at (0,0) {$w$};
      \node (v) at (-.4,.85) {$v$};
      \node (u) at ( .4,.85) {$u$};
      \node (s) at (0,1.8) {$s$};
      \node (t) at (.8,1.8) {$t$};
      \draw[dashed, bend right=15] (-.2,.2) to (-.62,.63);
      \draw[dashed, bend left=15]  ( .2,.2) to ( .62,.63);
      \draw[dashed, bend right=15] ( .22,1.03) to (-.22,1.58);
      \draw[dashed, bend left=15]  ( .58,1.03) to (1.02,1.58);
      
  \end{tikzpicture}
  \end{center}
\end{minipage}
\begin{minipage}{.75\textwidth}
\begin{example}
  Let $W = \{ w, v, u, s, t \}$ and define $\pcov$ by
  $w \pcov \{ v, u \}$ and $u \pcov \{ s, t \}$.
  This trivially satisfies \eqref{cov:tr} because each cover contains a world
  that does not have any cover.
  With $V(p) = \{ v \}$, $V(q) = \{ s \}$ and $V(r) = \{ t \}$,
  it can be shown that
  $w \models p \vee (q \vee r)$ but $w \not\models (p \vee q) \vee r$,
  invalidating associativity of $\vee$.
\end{example}
\end{minipage}

\vspace{.8em}
  We can obtain a proof system corresponding to this semantics by 
  weakening the disjunction rules from \cref{def:ll-system} as follows.

\begin{definition2}
  Let $\WL$, for \emph{weak lattice logic}, be the logic given by the rules
  $\hypr$, $\topr$, $\botr$, $\andel$, $\ander$ and $\andi$
  from \cref{def:ll-system}, together with:
  \begin{align*}
    &\infer[\orew]{\Gamma \vdash \chi \vee \xi}{\Gamma \vdash \phi \vee \psi \quad \phi \vdash \chi \quad \psi \vdash \xi}
    &&\infer[\orid]{\Gamma \vdash \phi}{\Gamma \vdash \phi \vee \phi} \\[.05in]
    &\infer[\oriw]{\Gamma \vdash \phi \vee \psi}{\Gamma \vdash \phi \vee \phi}
    &&\infer[\orcomm]{\Gamma \vdash \phi \vee \psi}{\Gamma \vdash \psi \vee \phi}
  \end{align*}
  We write $\Gamma \WLvdash \phi$ if the judgement $\Gamma \vdash \phi$ can
  be derived in $\WL$.
\end{definition2}

  We cannot have contexts in two of the premises of $\orew$
  as this would introduce distributivity.
  Also note that we can combine $\orew$ and $\orid$
  to obtain $\ore$.
  However, in absence of $\oril$ and $\orir$ we cannot derive
  $\orew$ from $\ore$.

  Write $\Gamma \WLmodels \phi$ if $\Gamma \models^{\mo{M}} \phi$ for
  all weak cover models $\mo{M}$.
  A routine induction on the structure of a proof of $\Gamma \WLvdash \phi$
  then yields soundness, i.e.~$\Gamma \WLvdash \phi$ implies $\Gamma \WLmodels \phi$.
 %
%
  Completeness follows from a modification of the canonical model construction from \cref{subsec:ll-completeness}.

\begin{definition2}
  Define the covering relation ${\WLcov} \subseteq \LLctx \times \power(\LLctx)$
  inductively by $\Rcovr$ and $\Rcovj$ from \cref{def:canon-mod},
  together with
  \begin{equation*}
    \infer[\Rcovw]{\Gamma \pcov \{ \{ \phi \}, \{ \psi \} \}}{\Gamma \in \Ant(\phi \vee \psi)} \qquad
  \end{equation*}
  As before, let $\WLv(p) = \Ant(p)$
  and define the canonical model as $\WLmo = (\LLctx, \WLcov, \WLv)$.
\end{definition2}

  This canonical model allows us to prove analogues of
  \cref{lem:cover,lem:truth}, so that:

\begin{theorem}\label{thm:wl-complete}
  For any $\Gamma \in \LLctx$ and $\phi \in \Pos$, we have
  $\Gamma \WLmodels \phi$ if and only if $\Gamma \WLvdash \phi$.
\end{theorem}

\section{Modal lattice logic}\label{sec:mll}

  We extend lattice logic with a modal operator $\heartsuit$.
  The resulting logic is a minimal modal logic that algebraically
  corresponds to a lattice accompanied by a unary monotone
  operator~$\heartsuit$.
  Formally, we define the language $\Modal$ and collection of contexts
  $\MLctx$ via:
  \begin{align*}
    \phi ::= p\in\Prop
      \mid \top
      \mid \bot
      \mid \phi \land \phi
      \mid \phi \lor \phi
      \mid \heartsuit\phi
      & &
    \Gamma ::= \cdot \mid \Gamma , \phi.  
  \end{align*}

\begin{definition2}
  Define the proof system $\ML$ for modal lattice logic as the
  extension of the inference rules in~\cref{def:ll-system} for lattice
  logic with the following ``monotonicity'' rule:
  \begin{equation*}
    \infer[\monr]{\Gamma \vdash \heartsuit\psi}
          {\Gamma \vdash \heartsuit\phi \qquad \phi \vdash \psi}
  \end{equation*}
  We write $\Gamma \vdash_{\ML} \phi$ to emphasise that
  sequent~$\Gamma \vdash \phi$ is derivable in this system.
\end{definition2}

\subsection{Modal cover models}

  Let us now show how to model modal lattice logic using cover
  semantics.
  We inerpret the modal operator~$\heartsuit$ by extending cover models
  with an additional cover relation~$\mcov$.
  We note that the cover relation $\mcov$ need not yield a cover system in the
  sense of \cref{def:cover-system}.

\begin{definition2}
  A \emph{modal cover system} is a tuple $(W, \pcov, \mcov)$ that
  consists of a cover system~$(W, \pcov)$ and a modal cover relation
  ${\mcov} \subseteq W \times \power(W)$ such that:
  \begin{equation}\tag{$\pcov\mcov$-transitivity}\label{pcov-mcov-tr}
    \text{if } w \pcov \alpha
    \text{ and } v \mcov \alpha_v
    \text{ for all } v \in \alpha,
    \text{ then } w \mcov \bigcup_{v \in \alpha} \alpha_v
  \end{equation}
  
  A \emph{modal cover model} $\mo{M} = (W, \pcov, \mcov, V)$
  consists of a modal cover system $(W, \pcov, \mcov)$ and a
  valuation $V : \Prop \to \Loc(W, \pcov)$.
  The interpretation of $\Modal$-formulas in a modal cover
  model $\mo{M}$ is given by extending the clauses from
  \cref{def:cover-model} with
  \begin{equation*}
    \mo{M}, w \models \heartsuit\phi
      \iff \text{there exists } \beta
           \text{ such that } w \mcov \beta \subseteq \ts{\phi}.
  \end{equation*}
\end{definition2}

  The relationship~$w \mcov \alpha$ may be intuitively understood as
  asserting that set~$\alpha$ is a collection of possible futures or
  refinement of knowledge that is currently known at world~$w$.
  The condition~\eqref{pcov-mcov-tr} states that
  refinements~$\alpha_v$ of members~$v$ in a locality~$\alpha$
  of a world~$w$ are collectively a refinement of $w$.
  Formally this condition ensures that the interpretation of every formula
  is a localised subset of $(W, \pcov)$.
  In light of this condition, a routine extension of the proof of
  \cref{prop:ll-sound} yields soundness for the proof system~$\ML$.

\begin{proposition}
  If $\Gamma \vdash_{\ML} \phi$ then $\Gamma \models^{\mo{M}} \phi$
  for every modal cover model $\mo{M}$.
\end{proposition}

  For completeness, we extend the construction from \cref{def:canon-mod}.

\begin{definition2}
  Define the cover relation $\MLcov$ via the clauses $\Rcovr$, $\Rcovb$
  and $\Rcovj$ from \cref{def:canon-mod}, and generate
  a modal cover relation ${\MLmcov} \subseteq \MLctx \times \power(\MLctx)$
  via:
  \begin{equation*}
    \infer[$\Mcovm$]
          {\Gamma \MLmcov \{\{ \phi \}\}}
          {\Gamma \in \Ant(\heartsuit\phi)}
    \quad
    \infer[$\Mcovb$]
          {\Gamma \MLmcov \emptyset}
          {\Gamma \in \Ant(\bot)}
    \quad
    \infer[$\Mcovj$]
          {\Gamma \MLmcov \alpha_1 \cup \alpha_2}
          {\Gamma \in \Ant(\phi \vee \psi) \quad \{\phi\} \MLmcov \alpha_1
                                           \quad \{\psi\} \MLmcov \alpha_2}
  \end{equation*}
  Define $\MLv(p) = \Ant(p)$ and let $\MLmo = (\MLctx, \MLcov, \MLmcov, \MLv)$.
\end{definition2}

\begin{lemma}
  The tuple $\MLmo = (\MLctx, \MLcov, \MLmcov, \MLv)$ is a modal cover model.
\end{lemma}
\begin{proof}
  It can be shown as in \cref{lem:cover} that $\MLcov$ satisfies~\eqref{cov:id}
  and~\eqref{cov:tr} and that $\MLv(p) \in \Loc(\MLctx, \MLcov)$
  for each $p$. For~\eqref{pcov-mcov-tr}, suppose
  $\Gamma \MLcov \alpha$ and $\Delta \MLmcov \beta_{\Delta}$ for all
  $\Delta \in \alpha$. We prove by induction on the construction of
  $\Gamma \MLcov \alpha$ that $\Gamma \MLmcov \bigcup_{\Delta \in \alpha} \beta_{\Delta}$.
  If it is constructed using $\Rcovr$ then we have $\Gamma \mcov \bigcup_{\Delta \in \alpha} \beta_{\Delta}$ by definition, and if it is constructed using $\Rcovb$ then
  $\bigcup_{\Delta \in \alpha} \beta_{\Delta} = \emptyset$ and we can 
  use $\Mcovb$.
  Lastly, if the last rule in the construction of $\Gamma \MLcov \alpha$
  is $\Rcovj$, then the desired cover follows from the induction hypothesis
  and $\Mcovj$.
\end{proof}

\begin{lemma}[Truth lemma]
  For all $\Gamma \in \MLctx$ and $\phi \in \Modal$, we have
  $\MLmo, \Gamma \models \phi$ iff~$\Gamma \vdash_{\ML} \phi$.
\end{lemma}
\begin{proof}
  We extend the proof of \cref{lem:truth} with one more case,
  accounting for formulas of the shape $\phi = \heartsuit\psi$.
  If $\Gamma \vdash_{\ML} \heartsuit\psi$ then by $\Mcovm$ we have
  $\Gamma \MLmcov \{ \{ \phi \} \} \subseteq \ts{\phi}$,
  so $\MLmo, \Gamma \models \heartsuit\psi$.
  For the converse, suppose $\MLmo, \Gamma \models \heartsuit\psi$.
  Then there exists a cover $\alpha$ such that
  $\Gamma \MLmcov \alpha \subseteq \ts{\psi}$.
  We use induction on the construction of $\Gamma \MLmcov \alpha$ to show
  that $\Gamma \vdash_{\ML} \heartsuit\psi$.
  
  \mycase{1}
    If $\Gamma \MLmcov \alpha$ is obtained using $\Mcovm$
    then there exists $\chi$ such that $\Gamma \vdash_{\ML} \heartsuit\chi$
    and $\{ \chi \} = \alpha$.
    The assumption $\alpha \subseteq \ts{\psi}$ entails $\{ \chi \} \in \ts{\psi}$,
    i.e.~$\MLmo, \{ \chi \} \models \psi$, so by the induction hypothesis
    $\chi \vdash \psi$. This allows us to use
    $\monr$ to obtain $\Gamma \vdash \heartsuit\psi$, as desired.
  
  \mycase{2}
    If $\Gamma \MLmcov \alpha$ is obtained using $\Mcovb$,
    then $\Gamma \vdash \bot$, so $\botr$ gives $\Gamma \vdash \heartsuit\psi$.
  
  \mycase{3}
    Finally, if $\Gamma \MLmcov \alpha$ is obtained using $\Mcovj$,
    then there exist formulas $\chi, \xi$ and covers $\alpha_1, \alpha_2$
    such that $\Gamma \in \Ant(\chi \vee \xi)$ and $\{ \chi \} \MLmcov \alpha_1$ and $\{ \xi \} \MLmcov \alpha_2$
    and $\alpha = \alpha_1 \cup \alpha_2$.
    Then $\alpha_1 \subseteq \ts{\psi}$ and $\alpha_2 \subseteq \ts{\psi}$,
    so by induction we get $\chi \vdash_{\ML} \heartsuit\psi$
    and $\xi \vdash_{\ML} \heartsuit\psi$.
    Using $\ore$ then gives $\Gamma \vdash_{\ML} \heartsuit\psi$.
\end{proof}

\begin{theorem}
  For any $\Gamma \in \MLctx$ and $\phi \in \Modal$, we have
  $\Gamma \models_{\ML} \phi$ if and only if $\Gamma \vdash_{\ML} \phi$.
\end{theorem}

\subsection{Further extensions}

The strength of a semantics for a minimal modal logic lies in its
ability to accommodate extensions of the logic with additional modal
axioms or inference rules.
The following table shows how cover semantics can accommodate some
common modal axioms and rules considered in the modal logic literature.
To model a logic with a property on the left, we impose the
corresponding condition on the right on a cover system for the logic.
\begin{center}

\begin{tabular}{ ll }
  \toprule
  Logical axiom or rule & Sufficient frame condition \\
  \midrule
  If $\Gamma \vdash \heartsuit\bot$ then $\Gamma \vdash \bot$
  & if $w \mcov \alpha$ and $v \pcov \emptyset$ for all $v \in \alpha$, then $w \pcov \emptyset$ \\
  If ${\cdot} \vdash \phi$ then $\Gamma \vdash \heartsuit{\phi}$
  & every world has a modal cover \\
  If $\Gamma \vdash \heartsuit{\phi} \land \heartsuit{\psi}$ then $\Gamma \vdash \heartsuit{(\phi \land \psi)}$
  & if $w \mcov \alpha$ and $w \mcov \beta$ then $w \mcov \gamma \subseteq \alpha \cap \beta$ for some $\gamma$ \\
  If $\Gamma \vdash \phi$ then $\Gamma \vdash \heartsuit{\phi}$
  & $w \mcov \{ w \}$ for all worlds \\
  If $\Gamma \vdash \heartsuit{\heartsuit{\phi}}$ then $\Gamma \vdash \heartsuit{\phi}$
  & $\mcov\mcov$-transitivity \\ \bottomrule
\end{tabular}
\end{center}

The canonical model~$\MLmo$ readily adapts to the extension of the
minimal logic with the rule that infers $\Gamma \vdash \bot$ from
$\Gamma \vdash \heartsuit\bot$, as shown by the below lemma.
Canonical models for other
extensions can be constructed by defining suitable cover relations,
akin to~\cite{Valliappan26b}.

\begin{lemma}
  Suppose we extend our minimal logic with~$\Gamma \vdash
  \heartsuit\bot$ implies $\Gamma \vdash \bot$.
  Then, for the canonical model $\MLmo$, we have that if $\Gamma \mcov
  \alpha$ and $\Delta \pcov \emptyset$ for all $\Delta \in \alpha$,
  then $\Gamma \pcov \emptyset$.
\end{lemma}
\begin{proof}
  By induction on the construction of $\Gamma \MLmcov \alpha$.
  The interesting case is when it is constructed using $\Mcovm$, for
  which we know $\Gamma \in \Ant(\heartsuit \phi)$ and $\{\phi\} \pcov
  \emptyset$ for some~$\phi$.
  We can show by induction on the construction that any~$\Delta \pcov
  \emptyset$ implies $\Delta \vdash \bot$, which means $\phi \vdash
  \bot$.
  By applying $\monr$ to $\Gamma \vdash \heartsuit \phi$ (obtained
  from $\Gamma \in \Ant(\heartsuit \phi)$) and $\phi \vdash \bot$ we
  have $\Gamma \vdash \heartsuit \bot$, to which we apply the given
  rule and conclude with $\Rcovb$ to obtain $\Gamma \pcov \emptyset$.
\end{proof}
%

\section{First-order lattice logic}\label{sec:fo}

  We extend lattice logic with constants,
  predicates and quantifiers.  Syntactically, we extend the proof
  system from \cref{def:ll-system} with the usual quantifier rules.
  Semantically, this is reflected by extending a cover system with a
  universe $U$ of names, and an interpretation of the constants and
  predicates.
  Completeness is proven constructively using a modification of the
  completeness for first-order intuitionistic
  logic~\cite[Section~8]{Goldblatt11a}.


\subsection{Cover models for first-order lattice logic}

  Let $\Pred$ be a set of predicate symbols, each accompanied by an arity,
  $\Cons$ a set of constants and $\Var$ a countably infinite set of variables.
  The set of terms is $\Terms = \Cons \cup \Var$,
  and the first-order language $\FO = \FO(\Pred, \Cons, \Var)$ and
  first-order contexts $\FOctx$ are given~by:
  \begin{equation*}
    \phi ::= P(t_1, \ldots, t_n)
      \mid \top
      \mid \bot
      \mid \phi \wedge \phi
      \mid \phi \vee \phi
      \mid \forall x \phi
      \mid \exists x \phi
    \qquad\qquad
    \Gamma ::= \cdot \mid \Gamma, \phi
  \end{equation*}
  where $P$ is an $n$-ary predicate, $t_1, \ldots, t_n \in \Terms$, and $x \in \Var$.
  We write $\phi(t/x)$ for the result of substituting every free occurrence
  of $x$ in $\phi$ with the term $t$.

\begin{definition2}
  The proof system $\FOL = \FOL(\Pred, \Cons, \Var)$ is given by
  extending the rules from \cref{def:ll-system} with
  the following quantifier rules:
  \begin{align*}
    \infer[\alli]{\Gamma \vdash \forall x \phi}{\Gamma \vdash \phi} 
    \quad\;
    \infer[\alle]{\Gamma \vdash \phi(t/x)}{\Gamma \vdash \forall x \phi}
    \quad\;
    \infer[\exi]{\Gamma \vdash \exists x \phi}{\Gamma \vdash \phi(t/x)}
    \quad\;
    \infer[\exe]{\Gamma \vdash \psi}{\Gamma \vdash \exists x \phi \qquad \phi \vdash \psi}
  \end{align*}
  where in $\alli$ $x$ is not free in $\Gamma$,
  and in $\exe$ $x$ is not free in $\psi$.
    As before with the $\ore$ rule in \cref{def:ll-system}, observe
    how the context variable~$\Gamma$ is absent in the second premise
    of the $\exe$ rule.
    This means
    $\phi \wedge \exists x \psi \not \vdash \exists x (\phi \wedge
    \psi)$ even when $x$ is not free in $\phi$.
\end{definition2}

\begin{lemma}
  The modus ponens $\mp$ rule
  $(\Gamma \vdash \phi \;\;\; \phi \vdash \psi)/(\Gamma \vdash \psi)$
  is derivable.
\end{lemma}
\begin{proof}
  Let $\Gamma$ be a context and $\phi, \psi$ two first-order formulas.
  Then the derivation
  \begin{equation*}
    \infer[\ore]
          {\Gamma \vdash \psi}
          {\infer[\oril]
                 {\Gamma \vdash \phi \vee \phi}
                 {\Gamma \vdash \phi} \qquad
           \phi \vdash \psi \qquad
           \phi \vdash \psi \qquad\qquad}
  \end{equation*}
  shows that $\mp$ is derivable.
\end{proof}

  The first-order language can be interpreted in cover frames with a
  universe $U$ of names and an interpretation $\I$ of the constants and
  predicates as follows.

\begin{definition2}
  A \emph{first-order cover model} is a structure $\mo{M} = (W, \pcov, U, \I)$
  where $(W, \pcov)$ is a cover system, $U$ is a universe of names and
  $\I$ is an interpretation that assigns to each constant $c$ an element
  $\I(c) \in U$, and to each $n$-ary predicate $P$ a map
  $\I(P) : U^n \to \Loc(W, \pcov)$.
  An \emph{assignment of the variables} for $\mo{M}$ is a function
  $\rho : \Var \to U$.
  We extend $\rho$ to a map $\Terms \to U$
  on terms by setting $\rho(c) = \I(c)$ for every constant $c$.
  Furthermore, we denote by $\rho[x := u]$ the assignment
  that sends $x$ to $u$ and acts as $\rho$ on all other variables.
  
  The interpretation of first-order formulas is given by
  \begin{alignat*}{2}
    &\mo{M}, w \models^{\rho} P(t_1, \ldots, t_n)
      &&\iff w \in \I(P)(\rho(t_1), \ldots, \rho(t_n)) \\
    &\mo{M}, w \models^{\rho} \top
      &&\phantom{\iff} \text{always} \\
    &\mo{M}, w \models^{\rho} \bot
      &&\iff w \pcov \emptyset \\
    &\mo{M}, w \models^{\rho} \phi \wedge \psi
      &&\iff \mo{M}, w \models^{\rho} \phi \text{ and } \mo{M}, w \models^{\rho} \psi \\
    &\mo{M}, w \models^{\rho} \phi \vee \psi
      &&\iff \text{there exists } \alpha \subseteq W
             \text{ such that } w \pcov \alpha \subseteq \ts{\phi}^{\rho} \cup \ts{\psi}^{\rho} \\
    &\mo{M}, w \models^{\rho} \forall x \phi
      &&\iff \mo{M}, w \models^{\rho[x := u]} \phi \text{ for all } u \in U \\
    &\mo{M}, w \models^{\rho} \exists x \phi
      &&\iff \text{there exists } \alpha \subseteq W
             \text{ such that } w \pcov \alpha \\
      &&&\phantom{\iff}
             \text{and for all } v \in \alpha
             \text{ we have } \mo{M}, v \models^{\rho[x := u]} \phi
             \text{ for some } u \in U
  \end{alignat*}
  Here $\ts{\phi}^{\rho} := \{ w \in W \mid \mo{M}, w \models^{\rho} \phi \}$
  is the \emph{truth set} of $\phi$ in $\mo{M}$ with assignment $\rho$,
  which is extended to contexts $\Gamma$ as expected.
  We write $\Gamma \models^{\mo{M}} \phi$ if
  $\ts{\Gamma}^{\rho} \subseteq \ts{\phi}^{\rho}$ for all assignments $\rho$. 
  Finally, we write $\Gamma \models_{\FOL} \phi$ if $\Gamma \models^{\mo{M}} \phi$
  for all first-order cover models $\mo{M}$ for $\FOL$.
\end{definition2}

  Note that we have
  \begin{equation}\label{eq:fo-ts}
    \ts{\forall x \phi}^{\rho} = \bigcap_{u \in U} \ts{\phi}^{\rho[x := u]}
    \quad\text{and}\quad
    \ts{\exists x \phi}^{\rho} = \op{\pcov}\Big(\bigcup_{u \in U} \ts{\phi}^{\rho[x := u]}\Big).
  \end{equation}

\begin{lemma}
  Let $\mo{M} = (W, \pcov, U, \I)$ be a first-order cover model and $\rho$
  an assignment of the variables.
  Then $\ts{\phi}^{\rho} \in \Loc(w, \pcov)$ for all $\phi \in \FO$.
\end{lemma}
\begin{proof}
  We extend the inductive proof of \cref{lem:persistence}.
  If $\phi = P(t_1, \ldots, t_n)$ then the
  statement holds by definition,
  and for quantified formulas we combine \cref{eq:fo-ts} and \cref{lem:localised}.
\end{proof}

\begin{theorem}[soundness]\label{thm:FO-sound}
  If $\Gamma \vdash_{\mc{F}} \phi$ then
  $\Gamma \models^{\mo{M}} \phi$ for every first-order cover model $\mo{M}$.
\end{theorem}

\subsection{Completeness}

  We fix a first order language $\FO = \FO(\Pred, \Cons, \Var)$.
  To construct a canonical model for $\FO$, we use an extended language
  $\FO^{ext} = (\Pred, \Cons \cup \Var, \Var')$ in which the elements of $\Var$
  are added to $\Cons$, and $\Var'$ is a fresh set of variables.
  Then any $\FO$-formula is an $\FO^{ext}$-sentence.

\begin{definition2}
  Let $\FOctx$ be the set of $\FO$-contexts and let $\FOdom = \Cons \cup \Var$.
  Define $\FOcov$ inductively on $\FOctx$ via the clauses from
  \cref{def:canon-mod} together with
  \begin{equation*}
    \infer[\RcovE]{\Gamma \FOcov \bigcup_{c \in \FOdom} \beta_c}
          {\Gamma \in \Ant(\exists x \phi) \qquad \{ \phi(c/x) \} \FOcov \beta_c \text{ for all } c \in \FOdom}
  \end{equation*}  
  For each $c \in \Cons$ define $\FOi(c) = c$,
  and for each $n$-ary predicate $P$ and terms $t_1, \ldots, t_n$,
  let $\FOi(P)(t_1, \ldots, t_n) := \Ant(P(t_1, \ldots, t_n))$.
  Finally, set $\FOmo := (\FOctx, \FOcov, \FOdom, \FOi)$.
\end{definition2}

\begin{lemma}\label{lem:FO-canon}
  The tuple $\FOmo = (\FOctx, \FOcov, \FOdom, \FOi)$ is a first-order
  cover model for $\FOL$.
\end{lemma}

  Recall that every formula $\phi$ in $\FO$ is a $\FO^{ext}$-sentence,
  so we can interpret $\phi$ in $\FOmo$ without giving an assignment
  of the variables. We obtain:

\begin{lemma}[Truth lemma]\label{lem:fo-truth}
  For all $\phi \in \FO$ and $\Gamma \in \FOctx$,
  $\FOmo, \Gamma \models \phi$ iff $\Gamma \in \Ant(\phi)$.
\end{lemma}
\begin{proof}
  We extend the inductive proof from \cref{lem:truth} with
  cases for the quantifier rules.

  \mycase{$\phi = \forall x \psi$}
  Suppose $\FOmo, \Gamma \models \forall x \psi$.
  Then by definition $\Gamma \in \ts{\psi(t/x)}$ for all $t \in U$,
  so by induction $\Gamma \in \Ant(\psi(t/x))$ for all $t \in U$.
  Let $y$ be a variable not occurring in $\Gamma$ or $\psi$,
  then $\Gamma \vdash \psi(y/x)$ and by $\alli$
  $\Gamma \vdash \forall y \psi(y/x)$.
  Combining $\alle$ and $\alli$ shows that $\forall y(\psi(y/x)) \vdash \forall x \psi$,
  so that $\mp$ yields $\Gamma \in \Ant(\forall x \psi)$.
  
  For the converse, suppose $\Gamma \in \Ant(\forall x \psi)$.
  Then $\Gamma \vdash \forall x \psi$, hence by $\alle$ we have
  $\Gamma \vdash \psi(t/x)$, i.e.~$\Gamma \in \Ant(\psi(t/x))$, for all $t \in U$.
  By induction $\FOmo, \Gamma \models \psi(t/x)$ for all $t \in U$,
  hence $\Gamma \in \bigcap_{t \in U} \ts{\psi(t/x)} = \ts{\forall x \psi}$,
  i.e.~$\FOmo, \Gamma \models \forall x \psi$.

  \mycase{$\phi = \exists x \psi$}
  Suppose $\FOmo, \Gamma \models \exists x \psi$.
  Then by definition there exists a cover $\alpha$ such that
  $\Gamma \pcov \alpha \subseteq \bigcup_{t \in \FOdom} \ts{\psi(t/x)}$,
  so by the induction hypothesis
  $\Gamma \pcov \alpha \subseteq \bigcup_{t \in \FOdom} \Ant(\psi(t/x))$.
  By $\exi$, $\psi(t/x) \vdash \exists x \psi$. This implies
  $\Ant(\psi(t/x)) \subseteq \Ant(\exists x \psi)$ for all terms $t$, so that
  $\Gamma \pcov \alpha \subseteq \Ant(\exists x \psi)$
  and by \cref{lem:FO-canon}, $\Gamma \in \Ant(\exists x \psi)$.
  
  For the converse, suppose $\Gamma \in \Ant(\exists x \psi)$.
  Then by $\RcovE$ and the induction hypothesis
  \begin{equation*}
    \Gamma \pcov \bigcup_{t \in \FOdom} \{ \psi(t/x) \} 
       \subseteq \bigcup_{t \in \FOdom} \Ant(\psi(t/x))
       =         \bigcup_{t \in \FOdom} \ts{\psi(t/x)} 
  \end{equation*}
  so by definition $\FOmo, \Gamma \models \exists x \psi$, i.e.~$\Gamma \in \ts{\exists x \psi}$.
\end{proof}

  Using the same proof as \cref{thm:ll-complete}, but appealing
  to \cref{lem:fo-truth}, yields:

\begin{theorem}
  For all $\phi \in \FO$ and $\Gamma \in \FOctx$, we have
  $\Gamma \models_{\FOL} \phi$ if and only if $\Gamma \vdash_{\FOL} \phi$.
\end{theorem}


\section{Program calculus based on lattice logic}\label{sec:pc}

In this section, we define and analyse a typed program
calculus~\pc~(for ``Lattice-based Program Calculus'') based on lattice
logic by assigning terms to the proof rules from earlier.
The language of types is in one-to-one correspondence with formulas
and is defined as follows:
\begin{align*}
   A ::= \iota \in \Base
     \mid 1
     \mid 0
     \mid A \times A
     \mid A + A
     & &
  \Gamma ::= \cdot \mid \Gamma , x : A \ (x \text{ not in } \Gamma)
\end{align*}
The set~$\Base$ denotes a set of atomic base types, $1$ and $0$
respectively denote the unit and empty type,~$A \times B$ denotes the
product of two types, and~$A + B$ denotes the sum of two types.
A context~$\Gamma$ is a finite list~$x_1 : A_1, \ldots, x_n : A_n$ of
unique type assignments to variables.

\begin{figure}[t]
\begin{mathpar}
  \inferrule{%
    }{%
      \Gamma,x : A \vdashv x : A
  }

  \inferrule{%
      \Gamma \vdashv x : A \\ (y\ \text{not in}\ \Gamma)
    }{%
      \Gamma, y : B \vdashv x : A
  }%

  \inferrule{%
      \Gamma \vdashv x : A 
    }{%
      \Gamma \vdash x : A
    }%
    
  \inferrule{%
    }{%
      \Gamma \vdash \unit : 1
  } \\

  \inferrule{%
      \Gamma \vdash t : 0
    }{%
      \Gamma \vdash \abort{t}  : A
  }

   \inferrule{%
     \Gamma \vdash t : A\\
     \Gamma \vdash u : B
    }{%
      \Gamma \vdash \pair{t}{u} : A \times B
   }

  \inferrule{%
      \Gamma \vdash t : A \times B
    }{%
      \Gamma \vdash \fst{t} : A
  }

  \inferrule{%
      \Gamma \vdash t : A \times B
    }{%
      \Gamma \vdash \snd{t} : B
  }

  \inferrule{%
     \Gamma \vdash t : A
    }{%
      \Gamma \vdash \inl{t} : A + B
  } \quad
  \inferrule{%
     \Gamma \vdash t : B
    }{%
      \Gamma \vdash \inr{t} : A + B
  } \quad
  \inferrule{%
    \Gamma \vdash s : A + B \\
    x_1 : A \vdash t_1 : C \\
    x_2 : B \vdash t_2 : C \\
    }{%
      \Gamma \vdash \match{s}{x_1}{t_1}{x_2}{t_2} : C
   }
\end{mathpar}
\caption{Well-typed terms in the program calculus~\pc.}
\label{fig:pc-syntax}
\end{figure}

The term language of \pc{} consists of variables ($x,y,\dots$) and term
constructs for the unit type ($\unit$), empty type ($\abort$), product
types ($\pairKw$,~$\fst$,~$\snd$) and sum types ($\inl$,~$\inr$
and~$\matchKw$).
The typing judgements for variables~($\Gamma \vdashv x : A$) and
terms~($\Gamma \vdash t : A$) defined in \cref{fig:pc-syntax}
respectively identify well-typed variables and terms in \pc{}.
The variable judgement~$\Gamma \vdashv x : A$ is derivable if and only
if $x : A \in \Gamma$.
Observe in particular the typing rule for the~$\matchKw$ construct:
given a \emph{scrutinee}~$\Gamma \vdash s : A + B$, the
\emph{branches}~$x_1 : A \vdash t_1 : C$ and $x_2 : B \vdash t_2 : C$
of a term~$\Gamma \vdash \match{s}{x_1}{t_1}{x_2}{t_2} : C$ cannot
access variables in~$\Gamma$.
In light of the $\matchKw$ construct, sum types in \pc{} enable a kind
of strict choice where the result of $\matchKw$ can only depend (if at
all) on the value underlying the scrutinee.

The equational theory for \pc{} is given in \cref{fig:pc-eqt}.
The $\eta$ rules state how a term of a given type can be expanded to
one in canonical form and the $\beta$ rules state how terms with
``detours'' can be reduced when an elimination term
construct~(e.g.~$\fst$) is applied to a corresponding introduction
construct~(e.g.~$\pairKw$).
The $\pi$ rules, known as \emph{permutation} rules~\cite{TroelstraS00}
or \emph{commuting conversions}, state that an elimination construct
can be permuted with the constructs~$\abort$ and $\matchKw$.
The grammar~$E$ in \cref{fig:pc-eqt} specifies the position
of~$\abort$ and $\matchKw$ within the elimination constructs where the
permutation rules are applicable.

\begin{figure}[t]
  \centering
  \begin{align}
& \tag{$\etaU$} \text{If } \Gamma \vdash t : 1 \text{ then }  t \teq \unit \\
& \tag{$\betaPF$} \fst{(\pair{t}{u})} \teq t \\
& \tag{$\betaPS$} \snd{(\pair{t}{u})} \teq u \\
& \tag{$\etaP$} \text{If } \Gamma \vdash t : A \times B \text{ then } t \teq \pair{(\fst{t})}{(\snd{t})} \\
& \tag{$\etaE$} \text{If } \Gamma \vdash t : 0 \text{ then } t \teq \abort t   \\
& \tag{$\etaS$} \text{If } \Gamma \vdash t : A + B \text{ then } t \teq \match{t}{x_1}{\inl{x_1}}{x_2}{\inr{x_2}} \\
& \tag{$\betaSL$} \match{(\inl{s})}{x_1}{t_1}{x_2}{t_2} \teq t_1[s/x_1] \\
& \tag{$\betaSR$} \match{(\inr{s})}{x_1}{t_1}{x_2}{t_2} \teq t_2[s/x_2] \\
& \tag{$\piEE$} E[\abort{t}] \teq \abort{t} \\
& \tag{$\piES$} E[\match{s}{x_1}{t_1}{x_2}{t_2}] \teq \match{s}{x_1}{E[t_1]}{x_2}{E[t_2]} \\
& \notag \qquad \text{ where } E[\ ] ::= \abort{[\ ]}
     \mid \fst{[\ ]}
     \mid \snd{[\ ]}
     \mid \match{[\ ]}{x_1}{t_1}{x_2}{t_2}. 
\end{align}
  \caption{Equational theory of the program calculus~\pc{}}
  \label{fig:pc-eqt}
\end{figure}

\subsection{Categorical semantics}

Our development in this section will rely on familiarity of some
elementary category theory.
Detailed definitions can be found in \cref{app:cat}, alongside a
description of our notation.
Briefly, recall that a category~$\mc{C}$ is \emph{cartesian} when
it has a final object\footnote{Following~\cite[Footnote~7]{Rut00}, we use \emph{final} instead of \emph{terminal}.} (an object~$1$ with morphisms~$\term_A : A
\to 1$) and products ($A \times B,~\projl,~\projl,~\pairm{-}{-}$) for
all objects ($A,B,C,\dots$) in $\mc{C}$, \emph{cocartesian} when it
has an initial object ($0,~\init_A : 0 \to A$) and coproducts ($A +
B,~\inlm,~\inrm,~\matchm{-}{-}$), and \emph{bicartesian} when it is
both cartesian and cocartesian.

The key tool in our categorical semantics is \emph{monad algebras}.
Recollect that a \emph{monad}~$T$ on category~$\mc{C}$ is an
endofunctor~$T : \mc{C} \to \mc{C}$ accompanied by a family of
morphisms~$\point_A : A \to T{A}$ and $\join_A : T^2{A} \to T{A}$
subject to the usual monad laws.
An \emph{algebra}~$\algO{A} = (A,\algM_A)$ for monad~$T$, or a
$T$-algebra, is an object~$A$ in $\mc{C}$ coupled with an ``algebra
map'' morphism~$\algM_A : T{A} \to A$ in $\mc{C}$ subject to certain
conditions, and a homomorphism~$h : \algO{A} \Rightarrow \algO{B}$ is
a morphism~$h : A \to B$ that commutes with the algebra maps.
The main idea is that the monad~$T$ will generalise the
operator~$\op{\pcov}$ from earlier while $T$-algebras will
generalise localised sets.

\begin{definition2}\label{def:cat-algs}
  For a category~$\mc{C}$ with a monad~$T : \mc{C} \to \mc{C}$, let
  $\algC{\mc{C}}{T}$ denote the category of ``$T$-algebras and plain
  maps''~\cite{Levy01}, whose objects are $T$-algebras and
  morphisms~$\algO{A} \to \algO{B}$ are $\mc{C}$-morphisms~$A \to B$
  between the $\mc{C}$-objects~$A$ and $B$ underlying the respective
  algebras.
\end{definition2}

The word ``plain'' here emphasises that a morphism in
$\algC{\mc{C}}{T}$ need not be a homomorphism, and distinguishes it
from the Eilenberg–Moore category of algebras and homomorphisms.

\begin{proposition}\label{prop:free-alg}
  There is a functor~$J : \mc{C} \to \algC{\mc{C}}{T}$ that maps an object~$A$
  in~$\mc{C}$ to the $T$-algebra~$(T{A},\join_{A} : T^2{A} \to T{A})$
  and a morphism~$f : A \to B$ in $\mc{C}$ to the morphism~$T{f} :
  T{A} \to T{B}$ in $\mc{C}$, which is a morphism~$(T{A},\join_{A})
  \to (T{B},\mu_{B})$ in $\algC{\mc{C}}{T}$.
\end{proposition}
\begin{lemma}[Key lemma for \cref{thm:cs-sound}]\label{lem:algs}
  Given an arbitrary bicartesian category~$\mc{C}$ equipped with a
  monad~$T$, the following hold for the category~$\algC{\mc{C}}{T}$
  given by \cref{def:cat-algs}:
  \begin{enumerate}
    \item\label{it:algs-1} $\algC{\mc{C}}{T}$ is a cartesian category.
    \item\label{it:algs-2} $J{0}$ is a weak (i.e. non-unique) initial
      object in $\algC{\mc{C}}{T}$ such that $\id_{J0} = \init_{J0}$
      and for any homomorphism~$h : \algO{A} \Rightarrow \algO{Z}$ we
      have $h \circ \init_{\algO{A}} = \init_{\algO{Z}} : J{0} \to
      \algO{Z}$.
    \item\label{it:algs-3} $J{(A+B)}$ is a weak coproduct of
      objects~$\algO{A}$ and $\algO{B}$ in $\algC{\mc{C}}{T}$ such
      that $\id_{J(A+B)} = [\inlm ,\inrm]$ and for any homomorphism~$h
      : \algO{C} \Rightarrow \algO{D}$ and plain morphisms~$f :
      \algO{A} \to \algO{C}$, $g : \algO{B} \to \algO{C}$, we have $h
      \after \matchm{f}{g} = \matchm{h \after f}{h \after g} :
      J{(A+B)} \to \algO{C}$.
    \item\label{it:algs-4} The following morphisms in
      $\algC{\mc{C}}{T}$ are homomorphisms for arbitrary
      $T$-algebras~$\algO{A},~\algO{B},~\algO{Z}$:
      \begin{enumerate}
        \item $\projl : \algO{A} \times \algO{B} \to \algO{A}$ and $\projr : \algO{A} \times \algO{B} \to \algO{B}$
         \item $\init_{\algO{A}} : J{0} \to \algO{A}$ and $\matchm{f}{g} : J{(A+B)} \to \algO{Z} $ for any~$f : \algO{A} \to \algO{Z}$, $g : \algO{B} \to \algO{Z}$      
       \end{enumerate}
  \end{enumerate}
\end{lemma}

Given a monad~$T$ on a bicartesian category~$\mc{C}$, let us refer to
the category~$\algC{\mc{C}}{T}$ as a \emph{categorical model} of \pc{}
when it is equipped with a valuation function~$V$ that assigns an
object in $\algC{\mc{C}}{T}$ to every base type~$\iota \in \Base$.
We interpret types and contexts in an arbitrary categorical model of
\pc{} as follows:
\begin{align*}
  \ts{\,\iota\,} &= V({\iota})
    &\ts{1} &= 1
    &\ts{A \times B} &= \ts{A} \times \ts{B} 
    &\ts{\,\cdot\,} &= 1 \\
  &
    &\ts{0} &= J(0)
    &\ts{A + B} &= J(\ts{A} + \ts{B})
    &\ts{\Gamma, x : A} &= \ts{\Gamma} \times \ts{A}
\end{align*}

The product of two interpetations is given by the cartesian structure
of $\algC{\mc{C}}{T}$ due to \cref{lem:algs}\eqref{it:algs-1}.
The algebra~$J{(0)}$ is a sufficiently well-behaved weak initial
object that, as stated in \cref{lem:algs}\eqref{it:algs-2}, validates
the expansion rule~$\etaE$ and permutation rules~$\piEE$ in
\cref{fig:pc-eqt}.
Similarly, $J(\eval{A} + \eval{B})$ is a sufficiently well-behaved
weak coproduct of the interpetations~$\eval{A}$ and $\eval{B}$ that,
as stated in \cref{lem:algs}\eqref{it:algs-3}, validates the
$\betaSL$,~$\betaSR$,~$\etaS$ and~$\piES$ rules in \pc{}.
Observe the slight abuse of notation here: the
$\mc{C}$-object~$\eval{A} + \eval{B}$ denotes the coproduct of the
$\mc{C}$-objects $\eval{A}$ and $\eval{B}$ underlying the
$T$-algebras~$\eval{A}$ and $\eval{B}$.

For every term~$\Gamma \vdash t : A$ in \pc{} we can show that there
is a morphism~$\eval{t} : \eval{\Gamma} \to \eval{A}$ in an arbitrary
categorical model of \pc{} by induction on the derivation of $\Gamma
\vdash t : A$.
This interpretation of terms can be shown to be equationally sound by
applying \cref{lem:algs}.
\begin{theorem}[Soundness of categorical semantics]\label{thm:cs-sound}
  For all terms~$\Gamma \vdash t : A$ and $\Gamma \vdash u : A$, if $t
  \teq u$ in the equational theory of \pc{} then $\eval{t} = \eval{u}$ in all categorical models of
  \pc{}.
\end{theorem}
\begin{remark}\label{rem:eqt}
  The equational theory of \pc{} could have been extended with the
  permutation rules~$(\piIE)$ and $(\piIS)$ below, which allow
  permutation for introduction constructs~$\inl$ and $\inr$.
  \begin{align}
    & \tag{$\piIE$} I[\abort{t}] \teq \abort{t}\\
    & \tag{$\piIS$} I[\match{s}{x_1}{t_1}{x_2}{t_2}] \teq \match{s}{x_1}{I[t_1]}{x_2}{I[t_2]} \\
    & \notag{} \qquad \text{ where } I[\ ] ::= \inl{[\ ]}
     \mid \inr{[\ ]}
  \end{align}
  We can now show that the extended theory admits stronger versions of
  the expansion rules~$(\etaE)$ and $(\etaS)$ in \cref{fig:pc-eqt}.
  These are respectively the rules~$(\etaES)$ and~$(\etaSS)$ below.
  \begin{align}
    & \notag{} \text{If } \Gamma \vdash s : 0 \text{ and } x : 0 \vdash t : C \text{ then } \\
    & \tag{$\etaES$} \qquad t[s/x] \teq \abort{s} \\
    & \notag{} \text{If } \Gamma \vdash s : A + B \text{ and } x : A + B \vdash t : C \text{ then } \\
    & \tag{$\etaSS$} \qquad t[s/x] \teq
    \match{s}{x_1}{t[\inl{x_1}/x]}{x_2}{t[\inr{x_2}/x]}
  \end{align}
  The stronger expansion rules allow us to show that the extended
  equational theory is sound and complete for bicartesian categories,
  giving much simpler categorical semantics for \pc{}.
  However the stronger expansion rules complicate normalisation and
  decision procedures
  significantly~\cite{Ghani95,AltenkirchDHS01,Lindley07}.
  In this section, we have identified a controlled equational theory
  for \pc{} thats evades such complications by categorifying cover
  semantics for lattice logic.
\end{remark}

\subsection{Denotational semantics using cover models}

While it was sufficient to interpret a formula~$\phi$ as a
subset~$\ts{\phi} \subseteq W$ for some given cover system~$(W,\pcov)$
previously, we need a refined interpretation for types.
In this subsection we develop cover semantics for $\pc$ by
interpreting types as \emph{families of sets} indexed by~$W$.

Recall that a family of sets~$X$ indexed by $W$ is a collection of
sets~$\{X_w\}_{w \in W}$ that consists of a set~$X_w$ for
each~$w \in W$.
Let $\family{W}$ be the category whose objects are given by families
of sets indexed by $W$ and morphisms~$X \natto Y$ are given by
families of functions~$\{X_w \to Y_w\}_{w \in W}$ for
objects~$X,Y \in \family{W}$.
It can be readily shown that $\family{W}$ is a bicartesian category.



\begin{definition2}
  A \emph{refined cover system} for \pc{} is a tuple~$(W,\CovF)$
  containing a set~$W$~and a monad~$\CovF : \family{W} \to
  \family{W}$.
  This means we have a function~$\CovF$ on families of $W$-indexed
  sets equipped with the below morphisms that satisfy the subsequent
  coherence conditions:
  \begin{itemize}
  \item $\iden_X : X \natto \Cov{X}$ for every $X \in \family{W}$
  \item $\trans{f} : \Cov{X} \natto \Cov{Y}$ for every
    $f : X \natto \Cov{Y}$
  \item $\trans{\trans{f} \after g} = \trans{f} \after \trans{g}$
  \item $\trans{\iden}= \id$ and $\trans{f} \after \iden = f $
  \end{itemize}
  The coherence conditions state that $\trans{-}$ is associative and
  $\iden$ is its unit, where $\id : X \natto X$ is the family of
  identity functions and $\after$ is composition of families of
  functions.
\end{definition2}

\begin{definition2}
  A \emph{localised family} is an algebra for the monad $\CovF :
  \family{W} \to \family{W}$.
  In detail, a localised family is a family of sets~$X$ accompanied by
  a family of functions~$\algM_X : \Cov{X} \natto X$ that satisfy the
  equations $\algM_X \after \iden_X = \id$ and
  $\algM_X \after \map{\algM_X} = \algM_X \after \trans{\id}$.
\end{definition2}

A \emph{refined cover model} for \pc{} is a triple~$(W,\CovF,V)$
containing a refined cover system~$(W,\CovF)$ and a valuation
function~$V$ that assigns a localised family to every base type~$\iota
\in \Base$.
Every refined cover system determines a
category~$\algC{\family{W}}{\CovF}$ of $\CovF$-algebras and plain
maps, which together with $V$ gives us a categorical model of \pc{}.
By virtue of \cref{thm:cs-sound}, we obtain an equationally sound
interpretation of types~$A$ and contexts~$\Gamma$ respectively as
objects~$\eval{A}$ and $\eval{\Gamma}$ in $\algC{\family{W}}{\CovF}$,
and terms~$\Gamma \vdash t : A$ as
morphisms~$\eval{t} : \eval{\Gamma} \natto \eval{A}$ in
$\algC{\family{W}}{\CovF}$.
\begin{corollary}[Soundness of denotational semantics]
  For all terms~$\Gamma \vdash t : A$ and $\Gamma \vdash u : A$, if
  $t \teq u$ in \pc{} then $\eval{t} = \eval{u}$ in
  $\algC{\family{W}}{\CovF}$ for all refined cover
  models~$(W,\CovF,V)$ of \pc{}.
\end{corollary}

For completeness of proof terms and their equational theory we can
once again construct a canonical model.
Define a family of
terms~$\Tm(A) = \{ t \mid \Gamma \vdash t : A\}_{\Gamma \in \Ctx}$
akin to the set of antecedents in \cref{subsec:ll-completeness}.
Also define a canonical model~$\pcmo = (\Ctx,\NCovF,\Tm)$, where
$\NCovF$ is defined inductively for every family~$X \in \family{\Ctx}$
and context~$\Gamma \in \Ctx$ by the set~$\NCov{\Gamma}{X}$ as:
\begin{equation*}
  \infer[]{\leaf(x) \in \NCov{\Gamma}{X}}{x \in X_\Gamma} \quad  
  \infer[]{\dead(t) \in \NCov{\Gamma}{X}}{t \in \Tm(0)_\Gamma} \quad
  \infer[]{\branch(t,m_1,m_2) \in
    \NCov{\Gamma}{X}}{t \in \Tm(A+B)_\Gamma \quad m_1 \in \NCov{\{A\}}{X} \quad m_2 \in \NCov{\{B\}}{X}}
\end{equation*}
The tags~$\leaf$, $\dead$ and $\branch$ are ``constructors'' in the
sense of type theory that record the applied construction rule within
the elements of the set~$\NCov{\Gamma}{X}$.
As before, we have:
\begin{theorem}[Completeness of denotational semantics]
  For all terms~$\Gamma \vdash t : A$ and $\Gamma \vdash u : A$, we
  have $\eval{t} = \eval{u}$ for all refined cover models of \pc{} if
  and only if $t \teq u$ in \pc{}.
\end{theorem}
\begin{proof}
  We show that if $\eval{t} = \eval{u}$ in $\pcmo$ then $t \teq u$ in
  \pc{} using a standard argument in normalisation by evaluation
  literature based on logical relations (akin to \cite[Section
    7]{ValliappanR19}).
\end{proof}


\section{Conclusion and future work}
  
We have investigated cover semantics for lattice logics.  Using
Goldblatt's work as a starting point, we used a simpler notion of
cover systems and provided constructive soundness and completeness
proofs for lattice logic as well as modal, first-order and program
calculus extensions.  This opens the door to myriad directions for
future research.

It would be interesting to further develop the model theory of cover
semantics. This could include a notion of morphism between cover
systems akin to~\cite[Definition~2.7]{Pac17}, developing generated
subframes and disjoint unions as in~\cite[Section~2.1]{BRV01}, and
developing a constructive categorical duality for (modal) lattices.

Another natural direction for further research is to capture more
modal lattice logics.  There are various approaches towards extending
lattice logic with modal operators, including extensions with
independent~\cite{ConEA21} and interacting~\cite{BezEA24} $\Box$- and
$\Diamond$-modalities, temporal extensions~\cite{Har16}, and
non-distributive description logics~\cite{BerEA23}.  It would be
interesting to see if these can all be studied using covers, thus
using cover semantics as a universal modal framework.  Additionally,
one could investigate how to handle tense modalities.

The embedding of lattice logic into classical monotone S4 from
\cref{subsec:embedding} warrants further study.  It can be viewed as
an analogue of the G\"odel-McKinsey-Tarski translation of
intuitionistic logic into classical normal
$\mathcal{S}4$~\cite{God33,McKTar48,DumLem59}, which gives rise to the
famous Blok-Esakia theorem~\cite{Blo76,Esa79,Esa19}.
Does this theorem have an analogue in the lattice logic~setting?
  
It would be interesting to investigate the connection between modal
and first-order lattice logic.  A similar approach was used to obtain
intuitionistic modal logics from classical
ones~\cite{Simpson94a,Gro26-im}.  In the setting of lattice logic, the
usual standard translation $\st_x$~\cite[Section~2.4]{BRV01}, using
the diamond-clause for $\heartsuit$, yields a translation of $\Modal$
into a the first-order language with one binary predicate and a unary
predicate for each proposition letter. What modal lattice logic is
such that derivability of $\Gamma \vdash \phi$ coincides with
derivability of $\st_x(\Gamma) \vdash \st_x(\phi)$?

Our categorical refinement of cover semantics could be extended to
model typed lambda calculi by leveraging general properties of the
category of algebras and plain maps~\cite{Levy01,Simpson92}.
We plan to extend the denotational semantics of \pc{} to modal lambda
calculi~\cite{BellinPR01,PfenningD01,Clouston18}, which currently lack
a uniform denotational semantics that also accounts for sum types.

\bibliography{cover.bib}

\clearpage
\appendix

\section{Proofs omitted in \texorpdfstring{\cref{sec:ll,sec:mll,sec:fo}}{Sections 2–4}}

\begin{proof}[Proof of \cref{lem:cover}]
  Identity follows immediately from $\Rcovr$. 
  For transitivity, suppose $\Gamma \LLcov \alpha$ and $\Delta \LLcov \beta_{\Delta}$
  for each $\Delta \in \alpha$. We prove by induction on the construction of
  $\alpha$ that $\Gamma \LLcov \bigcup_{\Delta \in \alpha} \beta_{\Delta}$.
  If $\alpha$ is constructed using $\Rcovr$ then $\alpha = \{ \Gamma
  \}$ and the statement is clear, and if $\alpha$ is constructed using
  $\Rcovb$ then $\alpha = \emptyset$, so that trivially $\Gamma \pcov
  \emptyset = \bigcup_{\Delta \in \alpha} \beta_{\Delta}$.  So suppose
  $\Gamma \in \Ant(\phi \vee \psi)$ and $\{ \phi \} \LLcov \alpha_1$
  and $\{ \psi \} \LLcov \alpha_2$.  Then by induction $\{ \phi \}
  \LLcov \bigcup_{\Delta \in \alpha_1} \beta_{\Delta}$ and $\{ \psi \}
  \LLcov \bigcup_{\Delta \in \alpha_2} \beta_{\Delta}$, so that
  $\Rcovj$ yields $\Gamma \LLcov \big(\bigcup_{\Delta \in \alpha_1}
  \beta_{\Delta}\big) \cup \big(\bigcup_{\Delta \in \alpha_2}
  \beta_{\Delta}\big) = \bigcup_{\Delta \in \alpha} \beta_{\Delta}$.
  
  To see that $\Ant(\phi) \in \Loc(\LLctx, \LLcov)$,
  suppose $\Gamma \LLcov \alpha \subseteq \Ant(\phi)$.
  We show by induction on a proof of $\Gamma \LLcov \alpha$
  that $\Gamma \in \Ant(\phi)$.
  If $\Gamma \LLcov \alpha$ is obtained from $\Rcovr$ then the assumption
  gives $\Gamma \in \Ant(\phi)$, and if it is obtained via $\Rcovb$
  then $\Gamma$ proves everything, including $\phi$.
  Finally, suppose $\Gamma \in \Ant(\psi \vee \chi)$,
  $\{ \psi \} \LLcov \alpha_1$, $\{ \chi \} \LLcov \alpha_2$
  and $\alpha = \alpha_1 \cup \alpha_2$.
  Then by the induction hypothesis we have $\{ \psi \} \in \Ant(\phi)$
  and $\{ \chi \} \in \Ant(\phi)$, so $\psi \vdash \phi$ and $\chi \vdash \phi$.
  It then follows from $\ore$ that $\Gamma \vdash \phi$,
  i.e.~$\Gamma \in \Ant(\phi)$, as desired.
\end{proof}

\begin{proof}[Proof of \cref{thm:FO-sound}]
  Fix an arbitrary first-order cover model $\mo{M}$.
  We use induction on the length of a derivation for $\Gamma \vdash_{\FOL} \phi$
  to show that $\ts{\Gamma}^{\rho} \subseteq \ts{\phi}^{\rho}$ for all
  assignments $\rho$.
  If the last rule is one of those from \cref{def:ll-system},
  then we proceed as in \cref{prop:ll-sound}.
  
  Suppose last rule in the derivation is $\alli$.
  Then by assumption $\ts{\Gamma}^{\rho} \subseteq \ts{\phi}^{\rho}$
  for every assignment $\rho$.
  Since $x$ is not free in $\Gamma$, we have
  $\ts{\Gamma}^{\rho} \subseteq \ts{\phi}^{\rho[x := u]}$ for all $u \in U$.
  This implies $\ts{\Gamma}^{\rho} \subseteq \bigcap_{u \in U} \ts{\phi}^{\rho[x := u]} = \ts{\forall x \phi}^{\rho}$.
  If the last rule is $\alle$, then by assumption
  $\ts{\Gamma}^{\rho} \subseteq \ts{\forall x \phi}^{\rho} = \bigcap_{u \in U} \ts{\phi}^{\rho[x:=u]}$, hence $\ts{\Gamma}^{\rho} \subseteq \ts{\phi}^{\rho[x := u]} = \ts{\phi(t/x)}^{\rho}$,
  for any $\rho$.
  
  Now suppose last rule in the derivation is $\exi$.
  Since $\ts{\phi(t/x)}^{\rho} \subseteq \bigcup_{u \in U} \ts{\phi}^{\rho[x := u]} = \ts{\exists x \phi}^{\rho}$ for any assignment $\rho$,
  it follows that
  $\ts{\Gamma}^{\rho} \subseteq \ts{\phi(t/x)}^{\rho}$ implies
  $\ts{\Gamma}^{\rho} \subseteq \ts{\exists x \phi}^{\rho}$.
  Finally, suppose the last rule is $\exe$.
  Then by assumption $\ts{\Gamma}^{\rho} \subseteq \ts{\exists x \phi}^{\rho}$
  and $\ts{\phi}^{\rho} \subseteq \ts{\psi}^{\rho}$ for every assignment $\rho$.
  Since $x$ does not occur free in $\psi$, we have
  $\ts{\phi}^{\rho[x := u]} \subseteq \ts{\psi}^{\rho[x := u]} = \ts{\psi}^{\rho}$
  for any assignment $\rho$, hence
  \begin{equation*}
    \ts{\exists x \phi}^{\rho}
      = \op{\pcov}\Big(\bigcup_{u \in U} \ts{\phi}^{\rho[x := u]}\Big)
      \subseteq \op{\pcov} \big(\ts{\psi}^{\rho} \big)
      = \ts{\psi}^{\rho},
  \end{equation*}
  as desired.
\end{proof}

\begin{proof}[Proof of \cref{lem:FO-canon}]
  We need to show that $(\FOctx, \FOcov)$ is a cover frame
  and $\FOi(P)(t_1, \ldots, t_n)$ is a localised subset of
  $(\FOctx, \FOcov)$ for every $n$-ary predicate $P$ and terms $t_1, \ldots, t_n$.
  
  \medskip\noindent
  \textit{$(\FOctx, \FOcov)$ is a cover frame.}
  Reflexivity of $\FOcov$ follows immediately from the definition of $\FOcov$.
  For transitivity, suppose $\Gamma \FOcov \alpha$ and $\Delta \FOcov \beta_{\Delta}$
  for each $\Delta \in \alpha$. We prove by induction on the construction of
  $\alpha$ that $\Gamma \FOcov \bigcup_{\Delta \in \alpha} \beta_{\Delta}$.
  The cases for $\Rcovr, \Rcovb$ and $\Rcovj$ proceed as in
  \cref{lem:cover}.
  For the additional case of $\RcovE$, suppose $\Gamma \in \Ant(\exists x \phi)$
  and $\{ \phi(c/x) \} \FOcov \alpha_c$ for all $c \in \FOdom$ and
  $\alpha = \bigcup_{c \in \FOdom} \alpha_c$.
  Then by the induction hypothesis $\{ \phi(c/x) \} \FOcov \bigcup_{\Delta \in \alpha_c} \beta_{\Delta}$,
  so $\RcovE$~gives
  \begin{equation*}
    \Gamma \FOcov \bigcup_{c \in \FOdom} \Big(\bigcup_{\Delta \in  \alpha_c} \beta_{\Delta} \Big)
      = \bigcup_{\Delta \in \alpha} \beta_{\Delta},
  \end{equation*}
  as desired.
  
  \medskip\noindent
  \textit{$\FOi(P)(t_1, \ldots, t_n)$ is localised.}
  Suppose $\Gamma \pcov \alpha \subseteq \Ant(P(t_1, \ldots, t_n))$.
  We use induction on the construction of $\alpha$ to show that
  $\Gamma \in \Ant(P(t_1, \ldots, t_n))$.
  If $\alpha$ is constructed using $\Rcovr$ or $\Rcovb$ then this is obvious.
  If $\alpha$ is constructed using $\Rcovj$ then there exists $\phi, \psi \in \FO$
  and $\alpha_1, \alpha_2 \subseteq \FOctx$
  such that $\Gamma \in \Ant(\phi \vee \psi)$ and $\{ \phi \} \FOcov \alpha_1$
  and $\{ \psi \} \FOcov \alpha_2$ and $\alpha = \alpha_1 \cup \alpha_2$.
  Then by induction $\phi \in \Ant(P(t_1, \ldots, t_n))$ and $\psi \in \Ant(P(t_1, \ldots, t_n))$,
  so that $\ore$ entails $\Gamma \in \Ant(P(t_1, \ldots, t_n))$.
  
  Finally, suppose $\alpha$ is constructed using $\RcovE$.
  Then there exists a formula $\phi$ and sets $\beta_c \subseteq \FOctx$
  such that $\Gamma \in \Ant(\exists x \phi)$ and $\{ \phi(c/x) \} \FOcov \beta_c$
  for each $c \in \FOdom$ and $\alpha = \bigcup_{c \in \FOdom} \beta_c$.
  This implies $\phi(c/x) \in \Ant(P(t_1, \ldots, t_n))$ for all
  $c \in \FOdom$.
  Pick a variable $y$ that does not appear in $\phi$ and is not equal to any of the $t_i$.
  Then we have $\phi(y/x) \vdash P(t_1, \ldots, t_n)$, hence by $\alli$
  we find $\phi(y/x) \vdash \forall x P(t_1, \ldots, t_n)$.
  Since $x$ is not free in $\forall x P(t_1, \ldots, t_n)$, we can use
  $\exe$ to deduce
  $\Gamma \vdash \forall x P(t_1, \ldots, t_n)$,
  hence by $\alli$ we get $\Gamma \vdash P(t_1, \ldots, t_n)$,
  i.e.~$\Gamma \in \Ant(P(t_1, \ldots, t_n))$, as desired.
\end{proof}

\section{Categorical preliminaries and some proofs omitted in \texorpdfstring{\cref{sec:pc}}{Sections 5}}\label{app:cat}

We assume familiarity with the concept of a category and a functor.
Given a category~$\mc{C}$, an object~$1$ is a \emph{final object}
in~$\mc{C}$ when it is accompanied by a family of unique
morphisms~$\term_A : A \to 1$, for objects~$A$ in $\mc{C}$.
Uniqueness means for any morphism~$h : A \to 1$ in $\mc{C}$, $h =
\term_A$.
An object~$0$ is an \emph{initial object} in~$\mc{C}$ when it is
accompanied by a family of unique morphisms~$\init_A : 0 \to A$.
A \emph{weak initial object} is an object~$0$ accompanied by a family
of morphisms~$\init_A : 0 \to A$ that need not be unique.

A \emph{product} of two objects~$A$ and~$B$ in a category~$\mc{C}$ is
an object~$A \times B$ accompanied by ``projection'' morphisms~$\projl
: A \times B \to A$ and $\projr : A \times B \to B$, and a ``pairing''
morphism~$\pairm{f}{g} : Z \to A \times B$ for any object~$Z$ with
morphisms~$f : Z \to A$ and $g : Z \to B$ in~$\mc{C}$.
These morphisms are subject to the conditions that:
\begin{itemize}
  \item $\projl \after \pairm{f}{g} = f$ and $\projr \after
    \pairm{f}{g} = g$
  \item for any $h :
Z \to A \times B$, if $\projl \after h = f$ and $\projr \after h = g$
then $h = \pairm{f}{g}$.
\end{itemize}
Dually, a \emph{coproduct} of two objects~$A$ and $B$ is an object~$A
+ B$ accompanied by ``injection'' morphisms~$\inlm : A \to A + B$ and
$\inrm : B \to A + B$, and a ``copairing'' morphism~$[f,g] : A + B \to
Z$ for any morphisms $f : A \to Z$ and $g : B \to Z$, subject to the
conditions that:
\begin{itemize}
  \item $[f,g] \circ \inlm = f$ and $[f,g] \circ \inrm = g$
  \item for any $h : A + B \to C$, if $h \after \inlm = f$ and $h
    \after \inrm = g$, then $h = \matchm{f}{g}$
\end{itemize}
A \emph{weak coproduct} of~$A$ and~$B$ is an object~$A + B$ defined
alike by omitting the last condition.
A \emph{monad}~$T$ on $\mc{C}$ is an
endofunctor~$T : \mc{C} \to \mc{C}$ with a family of
morphisms~$\point_A : A \to T{A}$ and $\join_A : T^2{A} \to T{A}$ such
that $\join$ is an ``associative operation'' in the sense that we
have~$\join_{A} \after \join_{T{A}} = \join_{A} \after T{\join_{A}} :
T^3 A \to T{A}$ for any object~$A$ in $\mc{C}$, and $\point$ is the
``unit'' of $\join$ in the sense
that~$\join_{A} \after T{\point_{A}} = \id_{T{A}}$
and~$\join_{A} \after \point_{T{A}} = \id_{T{A}}$.
Observe that we write~$T^2{A}$ for consecutive applications of $T$ as
$T{T{A}}$ and similarly for $T^3{A}$.
Additionally, $\point$ and $\join$ must be ``natural'' in the sense
that for any $f : A \to B$ in $\mc{C}$,
$T{f} \after \eta_A = \eta_B \after f$ and
$T{f} \after \mu_A = \mu_B \after T^2{f}$.

A \emph{monad algebra}~$\algO{A} = (A,\algM_A)$ for a monad~$T$ on
$\mc{C}$, known as a $T$-algebra, is an object~$A$ coupled with an
``algebra map'' morphism~$\algM_A : T{A} \to A$ in $\mc{C}$ such
that~$\algM_A \after \eta_A = id_A$ and~$\algM_A \after T{\algM_A} =
\algM_A \after \mu_A$.
A homomorphism~$h$ of $T$-algebras~$(A,\algM_A)$ and~$(B,\algM_B)$ is
a morphism~$h : A \to B$ that commutes with the algebra maps as~$h
\after \algM_A = \algM_B \after T{h}$.

\begin{proof}[Proof of \cref{prop:free-alg}]
  The morphism~$\join_{A}$ is an algebra map for the object~$T{A}$
  when it satisfies the equations~$\join_{A} \after \point_{T{A}} =
  \id_{T{A}}$ and $\join_{A} \after T{\join_{A}} = \join_A \after
  \join_{T{A}}$.
  The former is an instance of the second unit law of the monad~$T$
  and the latter is instance of the associativity law of $T$.
  The functor laws of~$J$ similarly follow readily from those of the
  functor~$T$.
\end{proof}

\begin{proof}[Proof of \cref{lem:algs}]
  It is given that $\mc{C}$ is a bicartesian category and $T$ is a
  monad.
  \begin{enumerate}
    \item We define the cartesian structure of $\algC{\mc{C}}{T}$ using the
      cartesian structure of $\mc{C}$.
      The terminal algebra is given by~$(1,\term_1 : T{(1)} \to 1)$
      and the product of two algebras~$\algO{A} = (A,\algM_A)$ and
      $\algO{B} = (B,\algM_B)$ is given by $\algO{A} \times \algO{B} =
      (A \times B, \algM_{A \times B})$ where $\algM_{A \times B} =
      \pairm{\algM_A \after T{\projl}}{\algM_B \after T{\projr}}$.
      We can show that~$\algO{A} \times \algO{B}$ is an algebra by
      leveraging the structure of the underlying algebras~$\algO{A}$
      and $\algO{B}$, while employing the properties of products in
      $\mc{C}$ and the accompanying monad $T$ where needed.
      For example, we show the condition~$\algM_{A \times B} \after
      \eta_{A \times B} = \id_{A \times B}$ on the algebra
      map~$\algM_{A \times B}$ as follows:
       \begin{align*}
         & \algM_{A \times B} \after \eta_{A \times B} \\
         & = \pairm{\algM_A \after T{\projl}}{\algM_B \after T{\projr}} \after \eta_{A \times B} \\
         & = \pairm{\algM_A \after T{\projl} \after \eta_{A \times B}}{\algM_B \after T{\projr} \after \eta_{A \times B}} \\
         & = \pairm{\algM_A \after \eta_{A} \after \projl}{\algM_B \after \eta_{B} \after \projr} \\
         & = \pairm{\id_{A} \after \projl}{\id_{B} \after \projr} \\
         & = \pairm{\projl}{\projr} \\
         & = \id_{A \times B}
         \end{align*}
      In a similar routine fashion, we can also show $\algM_{A \times
        B} \after T{\algM_{A \times B}} = \algM_{A \times B} \after
      \mu_{A \times B}$.%
    \item $J{0} = (T{0},\mu_0)$ is a weak initial object since we can
      define a morphism~$\init_{\algO{Z}} : J{0} \to \algO{Z}$ for any
      algebra~$\algO{Z}$ as $\init_{\algO{Z}} = \algM_Z \after
      T{\init_Z}$.
      Moreover, $J{0}$ satisfies $\id_{J0} = \init_{J0}$ as follows:
      \begin{align*}
         & \id_{J{0}} \\
         & = \id_{T0} \\
         & = \mu_0 \after T{\eta_0} \\
         & = \mu_0 \after T{\init_{T{0}}} \\
         & = \algM_{T{0}} \after T{\init_{T{0}}} \\
         & = \init_{J0}
      \end{align*}
      Similarly, for any homomorphism~$h : \algO{A} \Rightarrow
      \algO{Z}$ we have $h \circ \init_{\algO{A}} = \init_{\algO{Z}} :
      J{0} \to \algO{Z}$ as:
      \begin{align*}
         & h \circ \init_{\algO{A}} \\
         & = h \after \algM_A \after T{\init_A} \\
         & = \algM_Z \after T{h} \after T{\init_A} \\
         & = \algM_Z \after T{(h \after \init_A)} \\
         & = \algM_Z \after T{\init_Z} \\
         & = \init_{\algO{Z}}
      \end{align*}
      Effectively, we leverage the fact that $h$ is a homomorphism to
      ``commute'' arrows until it can be composed as $h \after \init_A
      : 0 \to Z$, which must be equivalent to the unique~$\init_Z : 0
      \to Z$.
    \item $J{(A + B)} = (T{(A + B)},\mu_{A + B})$ can be shown to be a
      weak coproduct object since we can define morphisms~$\inlm' : A
      \to T{(A + B)}$ as $\inlm' = T{\inlm} \after \eta_A$, $\inrm' :
      B \to T{(A + B)}$ as $\inrm' = T{\inrm} \after \eta_B$, and
      $\matchm{f}{g}' : T{(A + B)} \to C$ as $\matchm{f}{g}' = \algM_C
      \after T{\matchm{f}{g}}$.
      As before with $J{0}$, we can show $\id_{J(A+B)} =
      \matchm{\inlm'} {\inrm'}'$ by leveraging the uniqueness of
      $\matchm{-}{-}$ in $\mc{C}$ and monad laws of $T$, and $h \after
      \matchm{f}{g}' = \matchm{h \after f}{h \after g}'$ by also
      leveraging ability to commute~$h$.
    \item The projection morphisms~$\projl$ and $\projr$ in
      $\algC{\mc{C}}{T}$ can be shown to be homomorphisms by readily
      leveraging the algebra structure of products in
      $\algC{\mc{C}}{T}$.
      The morphism~$\matchm{f}{g}' : J{(A+B)} \to \algO{C} $ is a
      homomorphism for any~$f : \algO{A} \to \algO{C}$, $g : \algO{B}
      \to \algO{C}$ since:
      \begin{align*}
         & \matchm{f}{g}' \after \algM_{T(A + B)}  \\
         & = \matchm{f}{g}' \after \mu_{A + B} \\
         & = \algM_C \after T{\matchm{f}{g}} \after \mu_{A + B} \\
         & = \algM_C \after \mu_{C} \after T^{2}{\matchm{f}{g}} \\
         & = \algM_C \after T{\algM_C} \after T^{2}{\matchm{f}{g}}  \\
         & =  \algM_C \after T{(\algM_C \after T{\matchm{f}{g}})} \\
         & =  \algM_C \after T{(\matchm{f}{g}')}
      \end{align*}
      Similarly the morphism~$\init_{\algO{A}} : J{0} \to \algO{A}$ is too a homomorphism:
      \begin{align*}
         & \init_{\algO{A}} \after \algM_{T0}  \\
         & = \init_{\algO{A}} \after \mu_{0}  \\
         & = \algM_A \after T{\init_A} \after \mu_{0} \\
         & = \algM_A \after \mu_A \after  T^2{\init_A} \\
         & = \algM_A \after T{\algM_A} \after  T^2{\init_A}  \\
         & = \algM_A \after T{(\algM_A \after T{\init_A})}  \\
         & =  \algM_A \after T{\init_{\algO{A}}} \qedhere
      \end{align*}
  \end{enumerate}
\end{proof}

\end{document}